\documentclass[11pt, logo, onecolumn, copyright]{minimax}
\newcommand{\figw}[1]{#1\linewidth}
\newcommand{\subfigbox}[2]{\parbox{#1\linewidth}{#2}}
\newcommand{\tabfont}{\scriptsize}

\usepackage[authoryear, sort&compress, round]{natbib}
\let\cite\citep
\usepackage{xspace}
\usepackage{booktabs}
\usepackage[normalem]{ulem}
\usepackage{multirow}
\usepackage{array}
\usepackage{float}
\usepackage{adjustbox}
\usepackage{cleveref}
\usepackage{placeins}
\usepackage{amsmath,amssymb}

\newcommand{\sysname}{MFlashKV\xspace}
\newcommand{\model}{MiniMax-M4\xspace}
\newcommand{\us}{\,$\mu$s\xspace}

\author[1]{Weiqi~Xu}
\author[1,*]{Weiwei~Chen}
\author[1]{Xunhao~Lai}
\author[1]{Linxuan~Li}
\author[1]{Jize~Guo}
\author[1]{Simin~Xiong}
\author[1]{Yusen~Zhang}
\author[1]{Jiaqi~Zhuang}
\author[2]{Jie~Zhang}
\author[3]{Shengwen~Liang}
\author[1]{Junbin~Ruan}
\author[1]{Yanxi~Wu}
\author[1]{Xiaolong~Li}
\author[1]{Vito~Zhang}
\author[1]{Haichao~Zhu}
\author[1]{Xinjie~Zhang}
\author[1]{Mengge~Liu}
\author[1]{Xingyu~Huang}
\author[1]{Junjie~Yan}

\affil[1]{MiniMax}
\affil[2]{Peking University}
\affil[3]{University of Chinese Academy of Sciences}

\title{MFlashKV: LLM Model and Storage Infrastructure Co-Design for High-Performance Sparse Attention Serving}

\makeatletter
\renewcommand\AB@affilsepx{\par\protect\Affilfont}
\makeatother

\reportnumber{}
\paperurl{}

\hypersetup{pdftitle={MFlashKV: LLM Model and Storage Infrastructure Co-Design for High-Performance Sparse Attention Serving}, pdfauthor={MiniMax}}
\hypersetup{linkcolor=blue, urlcolor=blue, citecolor=blue}
\color{black}

\begin{abstract}
\vspace{-1em}
Sparse attention makes long-context LLM inference tractable, yet multi-turn agent workflows still accumulate massive KV histories across tool calls and reasoning turns. With relevant blocks shifting dynamically across steps, retaining the full KV state remains essential, quickly exhausting GPU HBM and costly host DRAM. Offloading cold KV to a disaggregated SSD pool offers scalable, low-cost capacity, but incurs long cross-node read latency. As existing sparse-attention offloading systems treat the model as a black box, they lose the opportunity to hide this latency behind inference computation.
\par\vspace{0.45em}%
We present \sysname, a model--storage co-design for serving sparse attention from an HBM--SSD hierarchy, saving the cost of additional host DRAM. Its key insight is to make KV selection timing a model design choice. Specifically, a trained 2-layer lookahead produces the actual selections that attention consumes, eliminating prediction-induced corrections and creating separate windows for selection and fetching. Learned index compression and a shared, page-aligned KV representation reduce the work within these windows: the index stays in HBM, and each missing KV block requires one 4\,KiB SSD read. To bound misses per window, a cache planner shares one exact-LRU HBM pool per GPU across layers and requests and warms it from prefill selections. A GPU-driven transport then batches asynchronous accesses for the remaining misses to local and remote SSDs without per-I/O CPU work at either endpoint. We apply \sysname to the 3T-parameter-class production model \model. \sysname preserves model accuracy and achieves HBM-level throughput while storing KV on SSDs. Compared with Janus, the state-of-the-art speculative prefetching system, \sysname delivers $1.5$--$1.8\times$ the output throughput and reduces latency per output token by 48--52\%. 

\end{abstract}

\begin{document}
\maketitle
\color{black}

\par\vspace{0.6em}
\begin{figure}[!ht]
    \centering
    \includegraphics[width=0.72\linewidth]{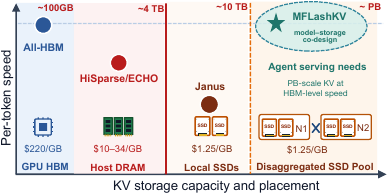}
    \caption{\textbf{Comparison of different sparse attention serving designs in terms of per-token speed and KV storage capacity.} \sysname co-designs the model and storage hierarchy to accommodate PB-scale KV histories on a disaggregated SSD pool while serving multi-turn agents at HBM-level speed.}
    \label{fig:pipeline}
\end{figure}

\hypersetup{linkcolor=black, urlcolor=black, citecolor=black}
\makeatletter
\renewcommand*\l@subsection{\@dottedtocline{2}{1.5em}{2.3em}}
\renewcommand*\l@subsubsection{\@dottedtocline{3}{3.8em}{3.2em}}
\makeatother
\clearpage
\begingroup
\setlength{\parskip}{3pt}
\tableofcontents
\endgroup
\clearpage

\hypersetup{linkcolor=blue, urlcolor=blue, citecolor=blue}
\color{black}
\setlength{\parindent}{0pt}

\section{Introduction}
\label{sec:intro}

Recently, large language models (LLMs) are moving beyond single-turn question answering to multi-turn agentic workflows \cite{li2025beyondsingle, guan2025evaluating, jimenez2024swebench}. An agent repeatedly reasons, invokes tools, and incorporates their outputs into its context through append prefill. Over many rounds, a single session accumulates hundreds of thousands of tokens, imposing tremendous computation and storage burdens. To alleviate the \(O(L^2)\) cost of full attention over a sequence of length~\(L\), several long-context models have adopted block sparse attention~\cite{nsa2025,moba2025,msa2026}. Specifically, at each sparse layer, a lightweight indexer selects the Top-\(k\) relevant blocks from the full KV history for the next attention computation. 

While sparse attention substantially reduces computation and memory traffic per step, the relevant blocks vary drastically across agent rounds and decoding steps. The storage system must therefore accommodate the entire KV history so it remains available. Systems such as HiSparse~\cite{hisparse2026} and ECHO~\cite{echo2026} address this capacity demand by caching only hot KV in GPU HBM and retaining the complete KV in host DRAM. However, this design strategy is no longer sustainable because of DRAM's cost ($\sim$22$\times$ more expensive than SSDs) and capacity limits. Our experiments show that the retained state of concurrently paused agent sessions can reach tens of terabytes, while a server node has up to 4 TB of DRAM.

Given DRAM capacity and cost constraints, NVMe SSDs have become a promising alternative for storing KV caches. Existing approaches combine dynamic sparse attention with SSD offloading to reap the capacity benefits from SSDs \cite{zheng2026solidattention, janus2026}. They typically hide the SSD read penalty (40\us per page) via computation--I/O overlapping. To this end, the storage system needs to know what to read in advance. However, block sparse attention identifies its final read set only immediately before the target layer performs attention, leaving no opportunity to overlap computation with SSD access \cite{zheng2026solidattention}. Speculative prefetching schemes, such as Janus \cite{janus2026}, can address this issue by prefetching the target read set earlier. Specifically, for each target layer using the Janus strategy, the indexer runs twice. The first pass uses an earlier hidden state to predict which blocks to prefetch, allowing SSD reads to overlap preceding computation. The second pass uses the target layer's own hidden state to determine the final Top-\(k\) and identify any missing blocks that require corrective reads. However, deploying Janus directly on production LLM systems faces three prominent challenges:

\noindent $\bullet$ \emph{Storage disaggregation imposes longer I/O latency than expected.}
Production LLM systems typically employ multiple storage nodes as a disaggregated SSD pool to support multi-turn agent serving, prefill--decode disaggregation, and global prefix deduplication under multi-node DP-EP deployment. Remote data access to the SSD pool relies on a remote CPU proxy to read data from SSDs into remote host memory and then have the remote CPU initiate an RDMA transfer, which adds software coordination to the critical path. 
In addition, as selected entries are scattered across the history, fetching misses individually produces massive small random reads. When each sparse KV entry (e.g., 256\,B per token) is smaller than an SSD's minimum read granularity (4\,KiB page), each miss still transfers an entire 4\,KiB page, wasting SSD bandwidth and inflating queueing latency.
Note that the entire batch is ready only when its last missing block reaches HBM. A single late remote read can therefore delay target-layer attention even after all local reads have completed.

\noindent $\bullet$ \emph{High overheads brought by block selection.}
While sparse attention reads a fixed number of KV blocks, the indexer that selects them must score the entire history. Thus, its cost grows linearly with context length while the rest of a layer's computation stays constant. During decoding at a 1M-token context, the indexer's share of per-layer time rises from \(16\%\) at batch size~2 to \(56\%\) at batch size~64 and \(63\%\) at batch size~128, and 16K-token append prefill shows the same scaling from \(17\%\) at 64K to \(66\%\) at 1M (cf. Section~\ref{sec:motivation}). A scan of this length cannot be hidden behind preceding computation: during decoding, the time it takes eats into the window available for KV prefetching, while during append prefill it directly inflates forward latency. The two-pass mechanism in Janus compounds this cost: even if every prediction is correct and every required block is already in HBM, attention must still wait for the second indexer pass. In addition, the index keys grow with context and compete with KV blocks for HBM space.

\noindent $\bullet$ \emph{Accuracy degradation induced by prefetching.}
Long I/O latency, together with block selection overheads, makes speculative prefetching schemes less effective. Moving selection one layer earlier, as Janus proposes, cannot hide such overheads. One may aggressively move selection two or three layers earlier. The difficulty comes from the changed hidden state available to the indexer. It can therefore change the selected blocks and impair model quality. In our preliminary experiments, directly substituting the pre-MoE state from two layers earlier without training adaptation reduces RULER-32K multi-key retrieval accuracy from \(81.8\%\) to \(70.2\%\).

The root cause of these challenges is the black-box nature of LLMs. Our key insight is that the model can be harnessed to determine a target layer's explicit read set from an earlier hidden state and simplify the block selection procedures. In response to these challenges, we introduce \emph{\sysname}, a model--storage co-design of sparse-attention serving that preserves model quality and hides block selection and fetching behind preceding computation. Figure \ref{fig:pipeline} compares prior works and \sysname in terms of per-token speed and KV storage capacity. \sysname accommodates PB-scale KV while performing agent serving at HBM-level speed.

To this end, \sysname first makes each layer's exact read set known early, and then makes both block selection and fetching short enough to hide behind the computation in between. Detailed technical contributions are as follows:

\noindent $\bullet$ \textbf{Architecture--storage co-design for early explicit selection.} We modify the block selection mechanism in our model so that prefetching no longer relies on prediction. Specifically, we train layer \(\ell\)'s indexer to explicitly determine its KV read set from the pre-MoE state of layer \(\ell-2\). As the selected Top-\(k\) block IDs become a native single-stage index, \sysname eliminates target-layer re-indexing and prediction-induced corrective reads in prior works, and the computation between the two layers becomes a window in which selection and fetching can be hidden. After continued training, our model with 2-layer lookahead maintains accuracy comparable to the original model across the evaluated tasks.

\noindent $\bullet$ \textbf{Attention--storage co-design for low indexing overhead.} \sysname reduces the indexer's computation so that block selection fits in the first part of this window. It uses Softmax Pool, a pooling operator learned with the model, to summarize every four neighboring index keys with one while preserving the keys that determine the selection, and stores the pooled keys in FP4. Each scan thus touches a quarter as many keys and fewer bytes per key, and completes within the source MoE block, delivering layer \(\ell\)'s final read set before layer \(\ell-1\) begins. The compressed keys also stay in HBM, so selection never waits on storage.

\noindent $\bullet$ \textbf{Sparse KV layout and high-performance cross-node reads.} 
\sysname then completes the selected reads within the rest of the window, by reading fewer blocks and making each read cheaper. A cache planner manages one exact-LRU pool per GPU shared across layers and requests and warms it from prefill selections, so that only a small fraction of the selected blocks must be read from SSDs. \sysname adopts a shared FP8 KV representation that maps each 16-token block to one aligned 4\,KiB page, so each distinct missing block requires a single SSD page read, eliminating I/O bandwidth wastage. To fetch the missing blocks, it constructs a GPU-initiated, CPU-bypass I/O engine that posts chained one-sided RDMA writes to the SSD pool directly and fetches blocks back over peer-to-peer RDMA. The GPU issues these reads asynchronously and overlaps them with layer \(\ell-1\)'s computation, without per-I/O coordination by the remote CPU.

\sysname has been deployed in a production LLM system running on a large-scale cluster. We evaluate it on a multi-node cluster testbed by replaying recorded agentic sessions. \sysname serves from SSDs at HBM-level performance: it reaches HBM-level throughput while the KV still fits in HBM, and its throughput keeps growing after the KV outgrows HBM. Against Janus, the state-of-the-art SSD-based system, \sysname delivers $1.5$--$1.8\times$ its throughput at about half its median TPOT. Compared with HiSparse, which keeps the history in host DRAM, \sysname delivers 25.3\% higher peak end-to-end throughput.

\section{Foundation of Sparse Attention}
\label{sec:bg}

\begin{figure}[t]
\centering
\includegraphics[width=\figw{0.78}]{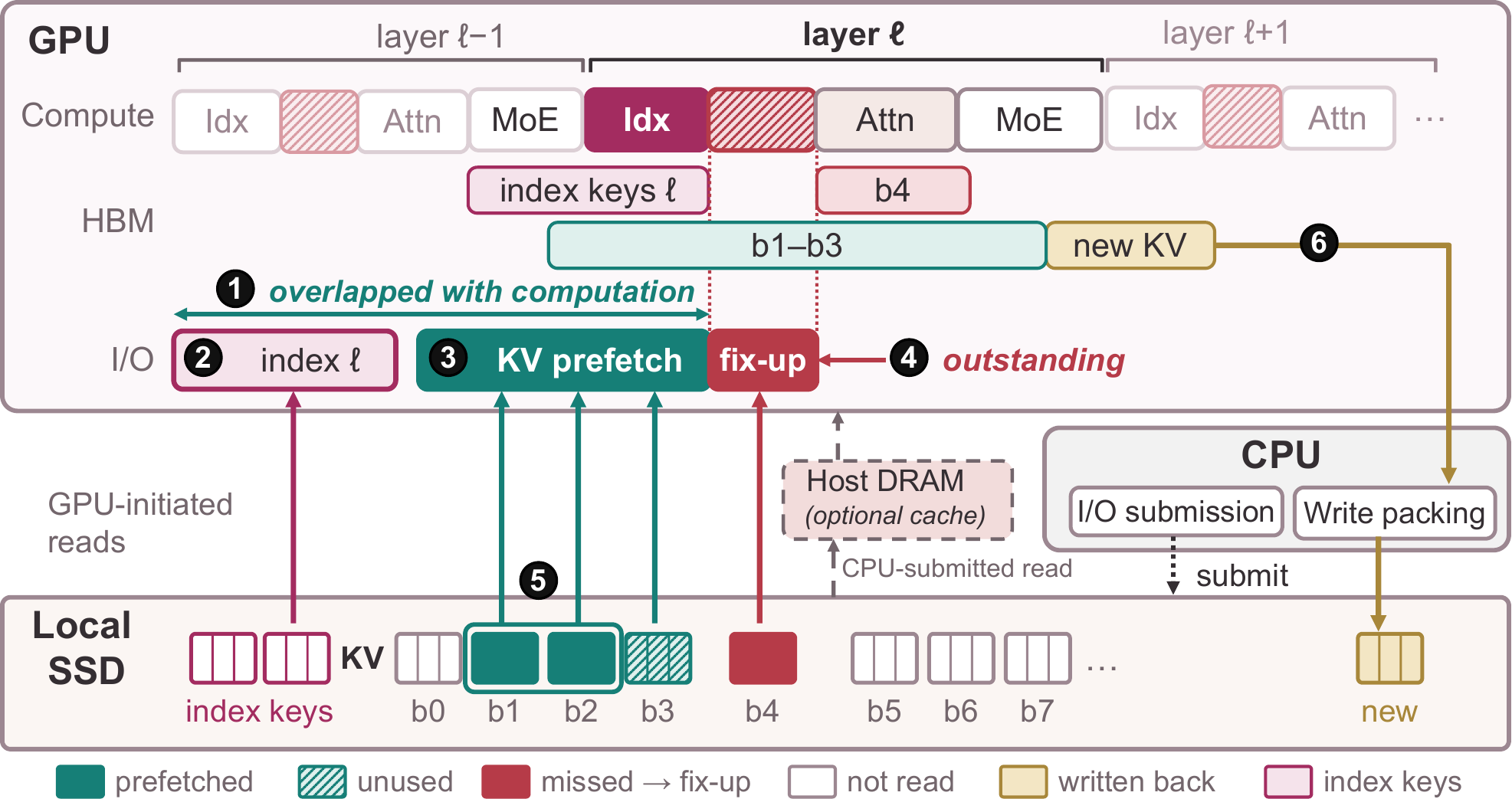}
\caption{SSD offloading for sparse attention with a fixed model, as in Janus~\cite{janus2026} (steady state, prediction distance $d=1$). Every layer~$\ell$ applies layer~$\ell+1$'s indexer to its hidden state to predict that layer's read set, and the predicted KV blocks are prefetched while computation proceeds. Each layer then recomputes its own exact Top-$k$ and must fix up the blocks the prediction missed before attention.}
\label{fig:bg-system}
\end{figure}

LLM inference comprises two phases: prefill and decode. Prefill processes all input tokens in parallel and emits the first output token. Decode then generates the remaining tokens autoregressively, one per step. Under full attention, each step attends to all preceding tokens, so recomputing their keys and values at every step would be prohibitively expensive on long sequences. Inference engines therefore maintain a key-value (KV) cache that stores them for reuse. While the KV caching strategy helps avoid redundant computations, it presents challenges under full attention, as its memory usage grows linearly with the length of the context. Furthermore, each decoding step requires access to the KV pairs of all preceding tokens, resulting in significant demands on both memory capacity and bandwidth, particularly in applications involving long contexts and high concurrency. To tackle these issues, state-of-the-art models such as DeepSeek-V4.1-Flash~\cite{deepseekv41flash2026} adopt sparse attention mechanisms.

Sparse attention restricts each query to a subset of the context and thereby reduces computation and KV cache access overheads. We characterize existing sparse attention solutions along three dimensions that answer \textit{how context is selected, at what granularity selection occurs, and which KV representations are used to compute attention.} (1) \textbf{Selection mechanism} determines how relevant context is identified. Solutions range from static patterns such as sliding windows and attention sinks~\cite{Longformer,streamingLLM}, to inference-time heuristics that score or evict tokens without retraining~\cite{h2o,quest,infinigen}, to learned selection trained jointly with the model~\cite{deepseekv3.2,msa2026}. (2) \textbf{Selection granularity} specifies the unit of selection.
Token-level selection~\cite{deepseekv3.2,infinigen} scores each historical token and selects the Top-$k$ individually, preserving accuracy at a scoring cost that grows with context length. Block-level selection~\cite{quest,moba2025,nsa2025,msa2026} selects fixed-size blocks of contiguous tokens---using either block-level summaries or intra-block aggregation of token index scores---improving memory access contiguity and amortizing selection overhead, though coarse blocks may admit less relevant tokens. (3) \textbf{KV representation} determines whether attention operates on the original per-token KV~\cite{deepseekv3.2,quest} or on entries compressed along the sequence dimension, such as NSA~\cite{nsa2025} and the Compressed Sparse Attention (CSA) in DeepSeek-V4 and DeepSeek-V4.1-Flash~\cite{deepseekv4_2026,deepseekv41flash2026}. 

Several frontier open-source LLMs, including
DeepSeek-V3.2~\cite{deepseekv3.2}, GLM-5~\cite{glm5_2026}, and MiniMax-M3~\cite{msa2026}, employ learned, query-dependent sparse attention over per-token KV, as does our target trillion-parameter model. Within this design space, DeepSeek-V3.2 selects individual tokens, whereas MiniMax-M3 and our target model select contiguous fixed-size blocks; operating at block granularity is naturally friendly to SSD offloading because each selected unit maps to a contiguous flash page rather than scattered sub-page reads. Such designs reduce attention computation and KV reads while largely preserving model quality, but they must retain the KV of every prior token, which accumulates across turns in agentic workloads. For trillion-parameter models, whose weights already occupy most of the HBM, this KV quickly exceeds the remaining capacity, and offloading it to host
DRAM~\cite{hisparse2026,wang2026flashoffloading} merely shifts the
bottleneck. In our DeepSWE traces, a median session occupies 5.48\,GB,
and sessions paused for tool calls must keep their KV. By Little's law,
a two-node serving unit hosts 1,700--4,000 such sessions, requiring
9.4--21.9\,TB, or 2.4--5.5$\times$ its 4\,TB of DRAM. SSDs offer far
more capacity at a much lower cost per byte, making SSD-based sparse
attention offloading~\cite{zheng2026solidattention,janus2026}, which keeps the full KV
cache on SSDs and fetches only the selected entries into HBM, a
cost-effective choice for production serving.

Figure~\ref{fig:bg-system} illustrates a representative architecture for SSD-backed sparse attention offloading. At the hardware level, the system comprises a GPU execution tier and an SSD storage tier. GPUs execute the model, CPUs manage metadata, and local SSDs back the retained KV history, with host DRAM optionally serving as an intermediate cache (a hierarchy shared by dense KV offloading~\cite{liu2025lmcache,tutti2026} and sparse systems~\cite{zheng2026solidattention}). At the I/O level, requests are submitted either by the CPU~\cite{liu2025lmcache} or directly by GPU kernels~\cite{tutti2026,janus2026}, and some systems use different paths for reads and writes~\cite{janus2026}. At the algorithm level, offloading systems reduce exposed I/O latency by pipelining KV loading with layer-wise computation~\cite{liu2025lmcache,tutti2026}, while sparse-attention systems further prefetch indexer keys in layer order~\cite{janus2026} and prefetch KV entries ahead of attention. KV prefetching either reuses the selections of the previous decoding step~\cite{zheng2026solidattention} or predicts the upcoming selections and issues corrective reads for misses~\cite{janus2026}. Systems also improve SSD access efficiency by consolidating KV entries into coarse-grained blocks~\cite{zheng2026solidattention}, batching transfers through GPU-native object abstractions~\cite{tutti2026}, coalescing adjacent reads, and packing scattered writes~\cite{janus2026}.

Although these designs effectively reduce I/O volume and hide SSD latency, they are all built on local SSDs attached to a single node. Production serving of trillion-parameter models, however, requires a disaggregated SSD pool across nodes to support multi-turn agent sessions, prefill--decode disaggregation, and global prefix deduplication under multi-node DP-EP deployment. Moving from local SSDs to this disaggregated setting exposes three challenges. First, remote SSD reads are too slow to hide within existing prefetch windows. Second, the indexer adds latency to the critical path. Third, existing prefetching cannot look far enough ahead without sacrificing model accuracy.

\section{Motivation}
\label{sec:motivation}

To examine why existing sparse-attention offloading designs struggle when serving trillion-parameter models over a disaggregated SSD pool, we characterize storage access, index placement and scoring, and lookahead behavior on our production platform. We study HiSparse~\cite{hisparse2026} and ECHO~\cite{echo2026}, which offload KV histories to host DRAM, alongside SolidAttention~\cite{zheng2026solidattention} and Janus~\cite{janus2026}, which target single-node local SSDs. Our testbed serves the 3T-parameter-class \model (68 layers) with three pipeline-parallel prefill instances and a multi-node decode instance (16-way data-parallel attention and expert parallelism), backed by a disaggregated pool of 32 low-latency NVMe SSDs across four nodes over RoCEv2, using DeepSWE coding-agent traces (Section~\ref{sec:eval-setup}).

\begin{figure}[t]
\centering
\includegraphics[width=\figw{0.72}]{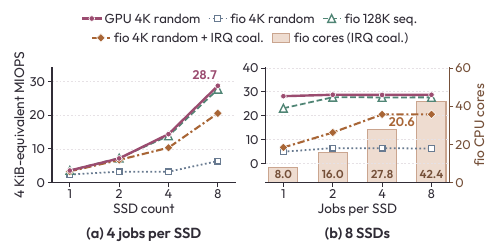}
\caption{Local reads at queue depth 128 per job.
\textbf{(a)}~1--8 SSDs at four jobs per SSD.
\textbf{(b)}~1--8 jobs per SSD on eight SSDs.
Lines show 4\,KiB-equivalent MIOPS, counting each 128\,KiB read as 32 blocks.
Bars in (b) show equivalent \texttt{fio} worker cores for 4\,KiB random
reads with interrupt coalescing.}
\label{fig:moti-io}
\end{figure}

\begin{table}[!ht]
\centering
\caption{Latency of 4\,KiB reads, in $\mu$s. Each remote fetch uses one SSD. Multi-block entries measure the time to complete the entire batch.}
\label{tab:moti-remote-latency}
\small
\renewcommand{\arraystretch}{1.12}
\begin{tabular*}{0.68\linewidth}{@{\extracolsep{\fill}}lrrr@{}}
\toprule
\textbf{Read path} & \textbf{Blocks} & \textbf{P50} & \textbf{P99} \\
\midrule
Local, fio at QD1         &  1 &  32.3 &  37.1 \\
Remote, single read       &  1 &  65.6 &  82.4 \\
Remote, batched           & 64 & 137.0 & 155.7 \\
Remote, serial completion & 16 & 802.1 & 825.6 \\
\bottomrule
\end{tabular*}
\end{table}

\textbf{Observation 1: Disaggregated SSDs raise read latency and computational usage, and sparse attention's small random reads amplify both.}
Unlike the local SSDs used by Janus~\cite{janus2026}, disaggregated SSDs scale capacity independently of the computation, allowing the inference system to serve more concurrent sessions. Reaching them, however, adds a network round trip to every read: the median latency of a 4\,KiB read doubles from 32.3\us locally to 65.6\us over RoCEv2 (Table~\ref{tab:moti-remote-latency}). It also adds work for whichever processor drives the read.

Driving reads from the host CPU is costly even before the network is involved. On eight local SSDs, fio with interrupt coalescing delivers 6.7\,MIOPS of 4\,KiB random reads with one job per SSD and saturates at 20.6\,MIOPS with four; doubling the jobs again raises CPU use from 27.8 to 42.4 equivalent cores without adding throughput (Figure~\ref{fig:moti-io}(b)). A remote read through the host costs more still, as the remote CPU must also buffer the data in host memory and forward it to the GPU, adding CPU--GPU synchronization and an unnecessary data transfer~\cite{tian2026gnof}. Submitting reads from the GPU removes this bottleneck: GPU-issued random reads scale nearly linearly with the number of SSDs (Figure~\ref{fig:moti-io}(a)) and reach 28.2\,MIOPS with a single job per SSD, on par with 128\,KiB sequential reads. However, existing GPU-initiated I/O, as in BaM~\cite{bam2023}, follows a synchronous lock-step model, in which each GPU thread submits a request and then spins on the completion queue until it returns. These spinning threads occupy GPU compute resources for the entire duration of every read, and the longer latency of remote SSDs lengthens the time they are held. CPU--GPU cooperative designs such as CoPilotIO~\cite{copilotio2026} move CQ polling back to the CPU with hardware-barrier wakeups, yet they dedicate host CPU cores to polling and reach only SSDs on the local PCIe fabric.

The access pattern of sparse attention amplifies both costs. The selected KV blocks are scattered across the sequence, so each layer issues many small random reads, and attention cannot start until the last of them has arrived. Every such read pays the per-request CPU or GPU cost above, and a read smaller than a page still transfers the whole page: fetching a single per-token 256\,B KV entry transfers 4\,KiB, wasting 93.8\% of the bytes. If the reads are issued one after another, each also pays a full round trip, so fetching 16 blocks takes 802.1\us at P50, nearly as long as an 812\us decode layer (Table~\ref{tab:moti-remote-latency}). Issued as one batch, 64 blocks complete in 137.0\us, only $2.1\times$ the latency of a single read, which cuts the per-block latency from 50.1\us to 2.1\us. \textit{This calls for a lightweight GPU-initiated I/O path that issues page-aligned reads in a batch as soon as the indexer identifies the missing blocks, and that holds neither CPU nor GPU compute while the reads are in flight.}

\begin{figure}[t]
\centering
\includegraphics[width=\figw{0.72}]{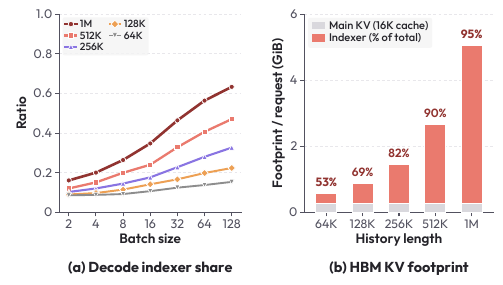}
\caption{Indexer compute and memory bottlenecks on \model.
\textbf{(a)}~Indexer share of per-layer decode time (indexer divided by indexer, sparse attention, and MoE; SSD I/O excluded) across batch sizes and history lengths. \textbf{(b)}~Per-request HBM KV footprint across history lengths when offloading main KV with a 16K-token HBM cache and keeping FP4 index keys resident.}
\label{fig:moti-indexer}
\end{figure}

\textbf{Observation 2: Sparse attention makes the downstream attention efficient but shifts
the bottleneck to the indexer that feeds it. }
To select the Top-$k$ blocks for each query, the indexer must still score every preceding
token, computation costing $O(L^2)$ per layer over a sequence of length $L$, versus
$O(Lk)$ for the sparse attention itself.
As shown in Figure~\ref{fig:moti-indexer}(a), during decoding each
layer's index scan grows linearly with both history
length and batch size, whereas sparse attention and MoE compute grow much more slowly because weight loading dominates at small batches. At a 1M-token history, the indexer's share of per-layer decode time rises from 16\% at batch size~2 to 56\% at batch size~64 and 63\% at batch size~128 (climbing from 14\% at 64K to 56\% at 1M at batch size~64); 16K-chunk append prefill exhibits the same scaling, rising from 17\% at 64K to 66\% at 1M. A scan of this size cannot be hidden behind the preceding layer: it outlasts the MoE block, and while the two overlap it competes with expert computation for the same compute units. Whether serialized or overlapped, the scan ends up on the critical path. More importantly, attention must wait for the scan to finish, even if all required KV blocks are already in HBM.

The indexer also dominates the HBM KV footprint once main KV is offloaded (Figure~\ref{fig:moti-indexer}(b)). Even after quantizing the native FP16 index keys (256\,B per token per layer) to unpooled FP4 (72\,B per token per layer, including scales), the index keys still take 22\% of per-request KV memory when all KV stays in HBM (against 256\,B for FP8 shared KV). Once KV offloading retains only a bounded working set in HBM (0.27\,GiB per request for a 16K-token cache), main KV stays fixed while the index keys grow linearly from 0.30\,GiB at 64K tokens to 4.78\,GiB at 1M, taking 53\%--95\% of each request's HBM KV footprint and limiting how many concurrent sessions fit on a GPU.

A direct remedy for both bottlenecks is to compress the index so that the scan is shorter and its HBM footprint is smaller, but naive compression sacrifices quality.
A typical solution is Qwen3.8-Flash-Next~\cite{qwen3.8}, which
compresses index keys along the sequence dimension via $4\times$ uniform average pooling (AvgPool), merging each fixed-size window of consecutive keys into one representative. Although this reduces both scan time and index size, AvgPool treats all tokens in a window equally and ignores their large differences in importance. As a result, the indexer may miss important keys, degrading model accuracy. On an unadapted pre-trained checkpoint of \model, applying $4\times$ AvgPool without retraining lowers RULER-32K multi-key retrieval accuracy from 81.8\% to 28.2\% (Table~\ref{tab:eval-tf}). \textit{This calls for a compact, HBM-resident index whose compression is learned with the model, so that the index scan fits behind preceding computation, index residency does not cap request concurrency once main KV is offloaded, and the keys that determine selection are preserved.}

\begin{figure}[t]
\centering
\includegraphics[width=\figw{0.68}]{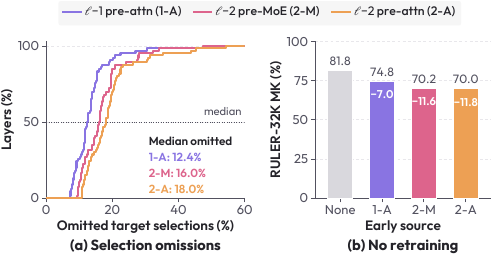}
\caption{Training-free lookahead. \textbf{(a)}~CDF of selection omission rates across layers 2--67, with equal weight per layer; the omission rate is one minus the Top-$k$ overlap with the target layer's own selection. \textbf{(b)}~RULER-32K \texttt{MK} accuracy when attention consumes the early selection without correction or retraining. None: layer-local baseline; 1-A: pre-attention state of layer $\ell-1$; 2-M and 2-A: pre-MoE and pre-attention states of layer $\ell-2$.}
\label{fig:moti-prefetch}
\end{figure}

\textbf{Observation 3: Without training adaptation, looking far enough ahead costs either critical-path reads or model accuracy.} Attention cannot proceed until all required KV blocks are ready in HBM. Preparing them involves running the indexer to select blocks and transferring the selected KV blocks from a disaggregated SSD pool. As Observations~1 and~2 indicate, both steps are slow, so the selection must be made as early as possible, while preserving accuracy, to leave enough slack to transfer the selected blocks. A straightforward way to meet this requirement is to predict each layer's selection several layers ahead. However, accurate prediction is non-trivial, and existing training-free schemes fall short of it. We follow Janus~\cite{janus2026} and feed the target layer's indexer with three earlier hidden states: the pre-attention state of layer $\ell-1$ (1-A), and the pre-MoE (2-M) and pre-attention (2-A) states of layer $\ell-2$. Because each indexer is trained only on its own layer's hidden state, these earlier inputs shift its selections. Although Janus reports recall above 96\% on its models, Figure~\ref{fig:moti-prefetch}(a) shows that the prediction is far less accurate on \model: in a typical layer, it misses 12.4\%, 16.0\%, and 18.0\% of the blocks the layer actually selects for 1-A, 2-M, and 2-A, respectively, and in the worst layers it misses about half (47--54\%). To preserve accuracy, Janus recomputes the exact selection and fetches the missed blocks through corrective reads. As shown in Figure~\ref{fig:moti-prefetch}(b), if attention instead uses the predicted blocks without correction, RULER-32K multi-key accuracy drops from 81.8\% to 74.8\%, 70.2\%, and 70.0\% for 1-A, 2-M, and 2-A, respectively. However, corrective reads fall back onto the critical path and stall attention, negating the benefit of prefetching and thus increasing inference latency~\cite{janus2026}. One key insight to resolve this dilemma is that earlier hidden states remain close to the target layer's input, with a cosine similarity of 0.85 to over 0.90 under target-layer normalization, suggesting that the indexer can learn to select accurately from them. \textit{This calls for training the model so that its early selection becomes its final selection: accurate enough for attention to consume directly, and early enough to hide remote reads.}

\section{\sysname Overview}
\label{sec:overview}

\begin{figure}[!ht]
\centering
\includegraphics[width=\linewidth]{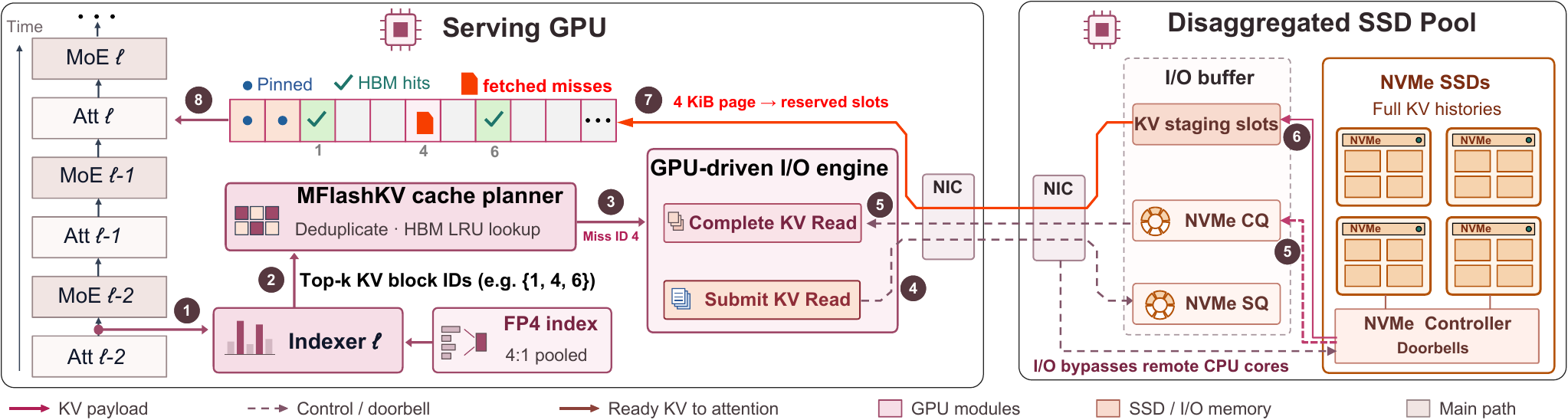}
\caption{\sysname architecture and per-layer KV read path.}
\label{fig:overview}
\end{figure}

Section~\ref{sec:motivation} shows why black-box offloading struggles over disaggregated SSDs: scattered remote reads incur high latency and processor overhead (Observation~1), uncompressed indexing burdens both compute and HBM capacity (Observation~2), and training-free lookahead trades accuracy for critical-path corrective reads (Observation~3). \sysname resolves all three through model--storage co-design, serving sparse attention from an HBM--SSD hierarchy without a host-DRAM KV tier (Figure~\ref{fig:overview}). To overcome the lookahead--accuracy dilemma, \sysname trains a \emph{2-layer lookahead} indexer so each layer announces its final read set early, eliminating target-layer re-indexing and corrective reads while opening a 1.5-layer window behind computation. To remove the indexing bottleneck, \emph{learned Softmax Pool compression with FP4 keys} keeps full-history indices resident in HBM and shortens each scan to fit within the source MoE block. Finally, to tame scattered cross-node I/O within the remaining window, a \emph{4\,KiB page-aligned shared-KV layout} maps every miss to a single SSD page, a \emph{global HBM cache planner} warmed from prefill shrinks the miss batch, and a \emph{GPU-driven RDMA--NVMe engine} executes local and remote reads in batches without occupying CPU or GPU cores while in flight.

\subsection{Architecture and Request Lifecycle}
\label{sec:overview-tiers}
\label{sec:overview-lifecycle}

\sysname organizes KV across two storage tiers (Figure~\ref{fig:overview}). On each \emph{serving GPU}, HBM holds model weights, runtime buffers, active sessions' full compressed index keys, pinned sink and local KV blocks, and one global HBM cache pool shared across all offloaded layers and requests. Three GPU-side modules drive each offloaded layer: a trained lookahead indexer, the \sysname cache planner, and a GPU-driven I/O engine. \emph{The disaggregated SSD pool} stores complete KV histories striped in 4\,KiB blocks across NVMe SSDs on serving and storage nodes, accessed uniformly over RDMA (via RNIC loopback for local SSDs) so KV placement is decoupled from the consuming GPU. Host DRAM is not a KV tier: storage endpoints expose only registered NVMe queues, doorbells, and bounded staging slots, requiring no per-I/O CPU work at either endpoint.

Under prefill--decode disaggregation, the two phases use this hierarchy according to their concurrency and access patterns. Prefill is compute-bound and admits far fewer concurrent requests than decode, so active prefill requests fit their full KV in HBM: when a turn arrives, the runtime looks up its cached prefix and uses the I/O engine to load historical KV and compressed index keys asynchronously from the SSD pool into prefill HBM before execution, then asynchronously offloads newly generated KV and index entries back to the SSD pool afterward while warming the decode cache with tail selections over RDMA (Section~\ref{sec:planner-warmup}). Decode, by contrast, batches many concurrent requests per GPU and selects historical blocks dynamically at every step; decode nodes therefore never migrate full histories, keeping only each session's compressed index and a bounded cached working set in HBM while fetching misses per layer. Completed decode KV blocks are written back to the SSD pool asynchronously (Section~\ref{sec:system-protocol}); when a session pauses, its HBM state is reclaimed once backing writes complete, allowing later turns to resume on any node.

Zooming into a single decode step, Figure~\ref{fig:overview} traces this per-layer read path for an offloaded decode layer~$\ell$. \ding{182}~Layer $\ell-2$'s pre-MoE state feeds layer $\ell$'s trained indexer, which scans the compressed FP4 index in HBM alongside preceding computation. \ding{183}~Its Top-$k$ IDs are the model's final selections, requiring no target-layer re-indexing or correction. \ding{184}~The cache planner deduplicates these IDs, maps hits to HBM slots, reserves slots for misses, and hands the miss batch to the I/O engine. \ding{185}~The engine's submit stage writes read commands to the target NVMe submission queues over RDMA, rings their doorbells, and returns immediately so no polling kernel occupies the GPU while the SSDs read pages into staging. Before layer~$\ell$ runs, the completion stage \ding{186}~checks the NVMe completion queues and transfers the 4\,KiB pages from \ding{187}~the KV staging slots \ding{188}~into their reserved HBM slots, after which \ding{189}~attention executes.

\subsection{Per-Layer Time Budget and Roadmap}
\label{sec:overview-budget}

Steps~\ding{182}--\ding{188} stay off the critical path of step~\ding{189} when they finish within the computation window opened by 2-layer lookahead. For an offloaded layer~$\ell$ ($\ell \ge 2$), once layer $\ell-2$'s pre-MoE state is ready, the main path still executes that layer's MoE block and the entire intervening layer~$\ell-1$ before layer~$\ell$'s attention consumes its KV, providing a time budget $A_\ell$ of
\begin{equation}
A_\ell=T^{\mathrm{MoE}}_{\ell-2}+T^{\mathrm{layer}}_{\ell-1},
\label{eq:lookahead-interval}
\end{equation}
where $T^{\mathrm{MoE}}_{\ell-2}$ and $T^{\mathrm{layer}}_{\ell-1}$ denote the execution times of layer $\ell-2$'s MoE block and the entire layer $\ell-1$, respectively. Let $T^{\mathrm{sel}}_\ell$ denote the time of selection and cache planning (\ding{182}--\ding{184}), and $T^{\mathrm{fetch}}_\ell$ denote the time from SSD read submission through completion into HBM (\ding{185}--\ding{188}); attention is not delayed if $T^{\mathrm{sel}}_\ell+T^{\mathrm{fetch}}_\ell\leq A_\ell$. Assigning each stage its own window yields a simple sufficient schedule:
\begin{equation}
T^{\mathrm{sel}}_\ell\leq T^{\mathrm{MoE}}_{\ell-2},
\qquad
T^{\mathrm{fetch}}_\ell\leq T^{\mathrm{layer}}_{\ell-1}.
\label{eq:stage-windows}
\end{equation}
These bounds are sufficient but not necessary, as slack in one stage can absorb overrun in the other.

The next three sections detail each term of this budget: Section~\ref{sec:arch} covers lookahead selection, index compression, and the page-aligned KV layout to open $A_\ell$, bound $T^{\mathrm{sel}}_\ell$, and eliminate sub-page read amplification in $T^{\mathrm{fetch}}_\ell$; Section~\ref{sec:planner} presents the global cache planner and prefill warm-up (miss count in $T^{\mathrm{fetch}}_\ell$); and Section~\ref{sec:system} describes the GPU-driven cross-node I/O engine (per-batch read cost in $T^{\mathrm{fetch}}_\ell$). The budget governs performance rather than correctness: attention waits on a readiness dependency, so a late read delays execution without ever dropping selected blocks.

\section{Lookahead Selection: Creating the Window}
\label{sec:arch}

Training-free speculation misses selected blocks, while consuming an unadapted early selection directly impairs retrieval; earlier residuals nevertheless remain similar to target-layer states (Observation~3). \sysname therefore changes the model so each offloaded layer's actual read set is known 1.5 layers before attention consumes it, opening the interval $A_\ell$ of Equation~\ref{eq:lookahead-interval}. Two further model-side choices make this interval usable: a compressed index keeps selection within the source MoE block, and a page-sized KV block makes each miss a single SSD read. We focus on the model--storage interface below; full architectural derivations and training ablations are detailed in MSA2~\cite{msa2_2026}.

\begin{figure}[t]
\centering
\includegraphics[width=\figw{0.72}]{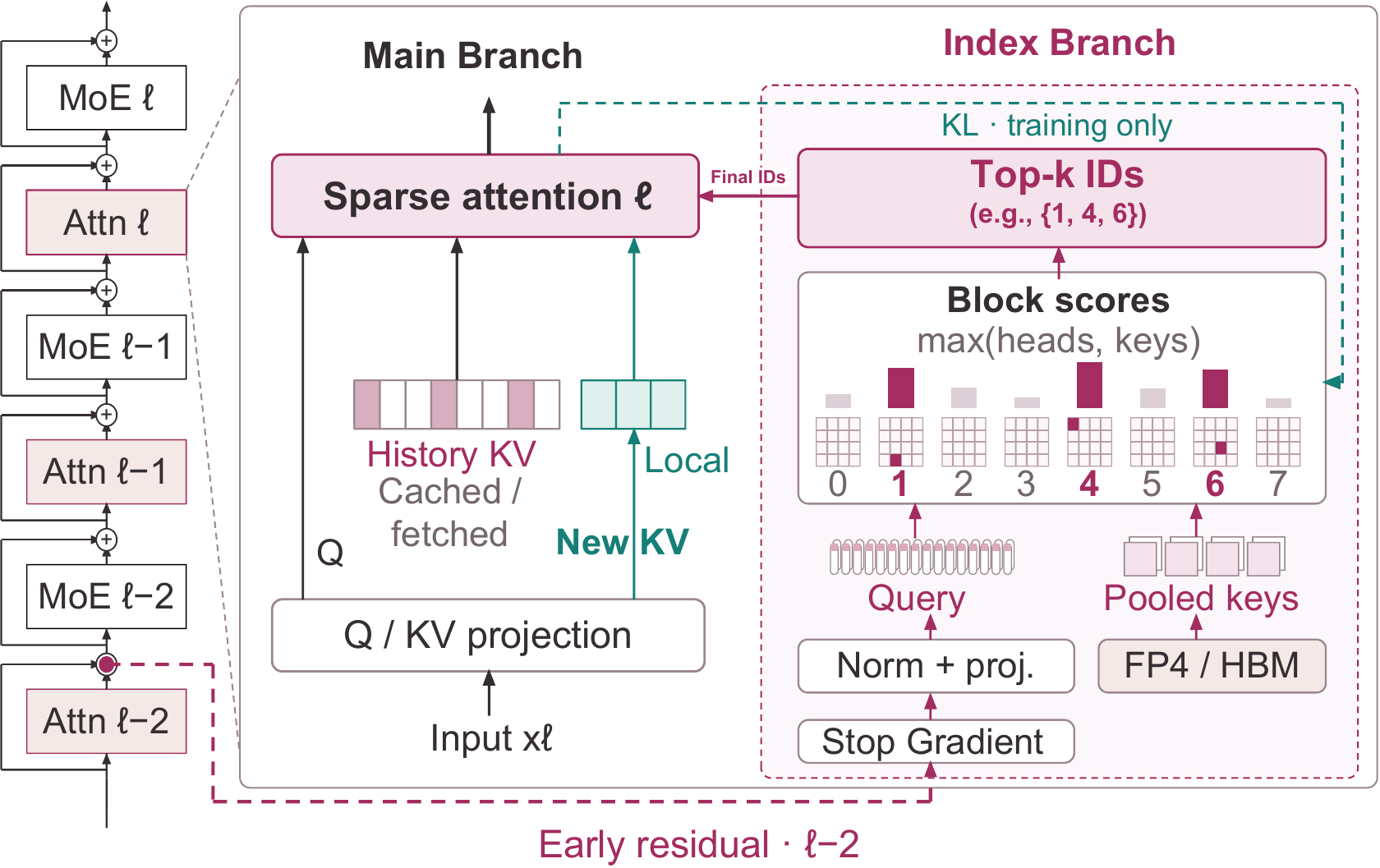}
\caption{2-layer lookahead. Layer $\ell$'s indexer re-normalizes layer $\ell-2$'s detached pre-MoE residual. Attention directly uses the resulting Top-$k$ set. Selected historical blocks are cached or prefetched. Layer $\ell$ produces local KV, including new tokens' KV, in HBM. The KL edge is training-only.}
\label{fig:arch-lookahead}
\end{figure}

\subsection{Learning the Actual Read Set Early}
\label{sec:arch-lookahead}

For layer $\ell$, let $x^{\mathrm{pre}}_{\ell-2}$ denote the residual state after layer $\ell-2$'s attention and before its MoE block. \sysname routes this state to layer $\ell$'s Index Branch (Figure~\ref{fig:arch-lookahead}):
\begin{equation}
\begin{aligned}
q^{\mathrm{idx}}_\ell &= f^{Q}_\ell\!\left(\mathrm{sg}(x^{\mathrm{pre}}_{\ell-2})\right),\quad
k^{\mathrm{idx}}_\ell = f^{K}_\ell\!\left(\mathrm{sg}(x^{\mathrm{pre}}_{\ell-2})\right),\\
\mathcal{I}_\ell &= \operatorname{TopKBlocks}\!\left(q^{\mathrm{idx}}_\ell,\bar K^{\mathrm{idx}}_\ell\right).
\end{aligned}
\label{eq:early-selection}
\end{equation}
Here $\mathrm{sg}(\cdot)$ is the stop-gradient operator that detaches the early residual before RMSNorm; $f^{Q}_\ell$ and $f^{K}_\ell$ re-normalize this detached residual with layer $\ell$'s attention-input RMSNorm parameters and apply layer $\ell$'s index projections and positional encoding to produce the current token's index queries $q^{\mathrm{idx}}_\ell$ and uncompressed index key $k^{\mathrm{idx}}_\ell$, without reusing layer $\ell-2$'s normalized state, query, or block IDs. Projecting both $q^{\mathrm{idx}}_\ell$ and $k^{\mathrm{idx}}_\ell$ from $x^{\mathrm{pre}}_{\ell-2}$ keeps the early queries and cached index keys in a shared representation space. $\bar K^{\mathrm{idx}}_\ell$ denotes the compressed index keys accumulated from prior tokens' $k^{\mathrm{idx}}_\ell$ (Section~\ref{sec:attn-index}). Specifically, the Index Branch uses $H_I=16$ index query heads and a single shared index key head of dimension $d_{\mathrm{idx}}=128$, and $\operatorname{TopKBlocks}(\cdot,\cdot)$ scores each 16-token candidate block via an exp-free maximum dot-product similarity over its $H_I$ heads and compressed keys to return the set $\mathcal{I}_\ell$ of Top-$k$ block IDs ($k=128$). Only the Index Branch moves to the early state; a token's Main Branch KV is still computed from layer $\ell$'s own input $x_\ell$ when layer $\ell$ runs.

Attention consumes $\mathcal{I}_\ell$ without a second selection pass, so prefetched and consumed selections always agree and no corrective read ever enters the critical path; preserving task quality requires adaptation (Section~\ref{sec:arch-train}). Prefetching concerns only the historical blocks in $\mathcal{I}_\ell$ that are absent from HBM; pinned sink and local blocks, including newly generated tokens, remain resident in HBM (Section~\ref{sec:attn-page}).

\subsection{Scheduling Selection and Fetching}
\label{sec:arch-schedule}

\begin{figure}[t]
\centering
\includegraphics[width=\figw{0.72}]{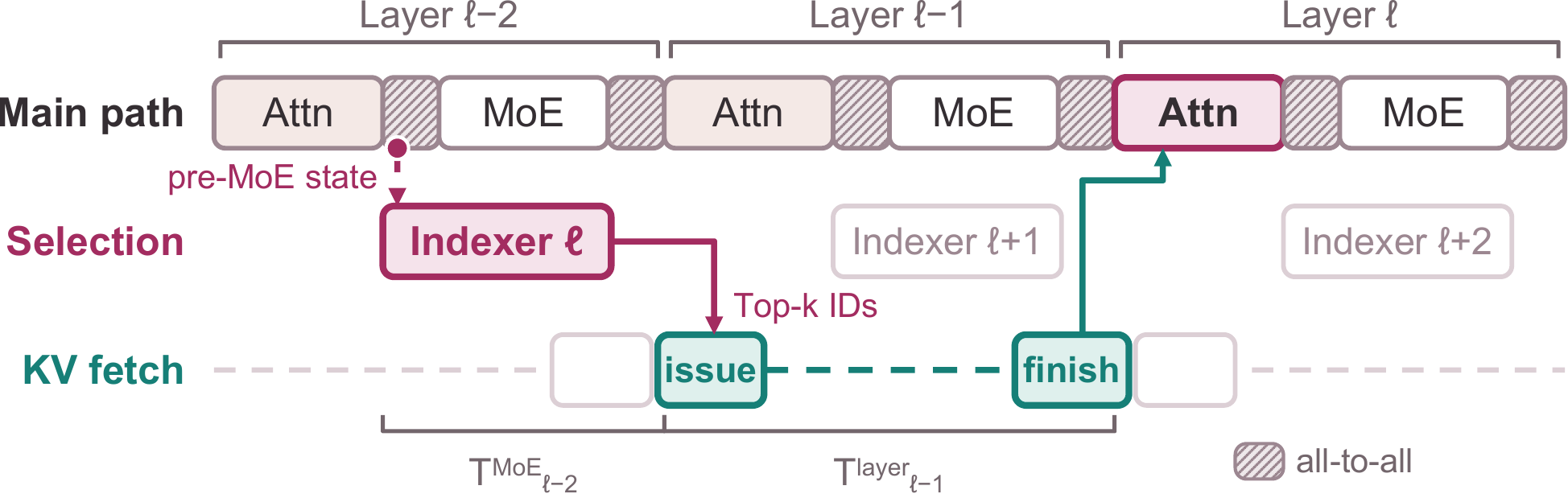}
\caption{Offloaded-layer schedule. Layer $\ell$'s indexer overlaps layer $\ell-2$'s MoE block. KV reads overlap layer $\ell-1$ and finish before layer $\ell$'s attention. Hatched boxes mark all-to-all communication when experts are parallelized across GPUs, and faded boxes mark neighboring layers.}
\label{fig:arch-schedule}
\end{figure}

Figure~\ref{fig:arch-schedule} shows how the two windows of Equation~\ref{eq:stage-windows} map onto execution. The indexer runs on a side stream as soon as $x^{\mathrm{pre}}_{\ell-2}$ is available, concurrently with the source layer's MoE block; when experts are parallelized across GPUs, it fills the block's all-to-all phases, during which the GPU's compute units would otherwise sit idle. Once selection and planning finish, the I/O engine issues the misses, layer $\ell-1$ proceeds while the reads are in flight, and \texttt{finish} collects them before layer $\ell$ begins (Section~\ref{sec:system-protocol}). This pre-MoE tap point balances scheduling slack against representation drift. Taking the pre-attention state of layer $\ell-1$ (\texttt{1-A}) would run the indexer alongside layer $\ell-1$'s attention without an MoE all-to-all gap and force selection and remote fetches to share a single layer, whereas moving further back to layer $\ell-2$'s pre-attention state (\texttt{2-A}) adds another attention block of drift without improving the schedule. Starting from layer $\ell-2$'s pre-MoE state (\texttt{2-M}) aligns selection with layer $\ell-2$'s MoE communication while reserving all of layer $\ell-1$ for remote KV fetching.

\noindent\textbf{Layers without a window.} Layers 0 and 1 have no source two layers earlier; they index from their own inputs and keep their KV in HBM. Layers 2--5 draw their lookahead state from \model's four dense layers (layers 0--3), which in our expert-parallel deployment have no all-to-all phase for the indexer to fill, and layers 2--4 likewise overlap their KV fetches with a shorter preceding dense layer; they are still served from SSDs like all later layers, introducing only minor read stalls at small batches that vanish as batch size grows (Section~\ref{sec:eval-e2e}).

\noindent\textbf{Prefill execution.} Because prefill holds each active request's matched prefix KV and compressed index in HBM (Section~\ref{sec:overview-lifecycle}), it omits Figure~\ref{fig:arch-schedule}'s per-layer \texttt{issue}/\texttt{finish} fetch path. Instead, each offloaded layer runs the same adapted two-layer lookahead selector directly in HBM, preserving train--prefill--decode consistency while generating compressed index keys for new tokens (Section~\ref{sec:attn-index}) and recording tail Top-$k$ selections for decode warm-up (Section~\ref{sec:planner-warmup}).

\subsection{Keeping Selection Within Its Window}
\label{sec:attn-index}

Lookahead moves selection off the decode attention path only if the index scan fits within the source MoE block ($T^{\mathrm{sel}}_\ell\leq T^{\mathrm{MoE}}_{\ell-2}$ in Equation~\ref{eq:stage-windows}). However, an uncompressed scan grows linearly with history while the MoE block's duration stays fixed, so at long contexts it overruns the MoE interval and eats into the fetch window (Observation~2). \sysname therefore compresses the index to shorten the scan itself, which also reduces HBM index-scan overhead during long-context prefill.

\noindent\textbf{Learned pooling shortens the scan.} Uniform $4\times$ AvgPool dilutes high-scoring keys and collapses retrieval (Observation~2). \sysname instead applies \emph{Softmax Pool}, which summarizes each non-overlapping window~$i$ of four consecutive $d_{\mathrm{idx}}$-dimensional index keys ($d_{\mathrm{idx}}=128$) using a per-layer learnable probe $\hat q_\ell\in\mathbb{R}^{d_{\mathrm{idx}}}$ (Section~\ref{sec:arch-train}). Omitting the layer and $\mathrm{idx}$ sub/superscripts for brevity, let $k_{4i+j}\in\mathbb{R}^{d_{\mathrm{idx}}}$ ($j\in\{0,1,2,3\}$) be the $j$-th raw index key in window~$i$; its pooled key $\bar k_i$ and normalized pooling weights $w_{ij}$ (with $\operatorname{softmax}_j$ taken over $j\in\{0,1,2,3\}$) are:
\begin{equation}
\bar k_i=\textstyle\sum_{j=0}^{3}w_{ij}k_{4i+j},\;\;
w_{ij}=\operatorname{softmax}_j\!\big(\hat q_\ell k_{4i+j}^{\top}/\sqrt{d_{\mathrm{idx}}}\big).
\label{eq:softmax-pool}
\end{equation}
Through a single local dot-product softmax, the query-aligned probe assigns higher weights to salient keys so they dominate their pooled representative (Figure~\ref{fig:design-layout}, top). Each 16-token block yields four stored pooled keys, preserving block boundaries while reducing scan length and key count fourfold. During decoding, newly generated tokens reside in the pinned tail block until four consecutive tokens accumulate, at which point Softmax Pool compresses them into one entry appended to $\bar K^{\mathrm{idx}}_\ell$. The shortened scan can thus be hidden behind the source MoE block, satisfying the selection window of Equation~\ref{eq:stage-windows}.

\noindent\textbf{Low-bit keys shrink each scored key.} Quantizing native FP16 index keys from 256\,B to FP4 still leaves 72\,B per token and layer once 8\,B of scales are included (Observation~2). Combining FP4 storage with $4\times$ Softmax Pool amortizes each 72\,B pooled key across four tokens, bringing the index footprint down to 18\,B per token and layer. Across a 16-token block, this shrinks index storage from 4,096\,B in FP16 to 288\,B, a $14.2\times$ overall reduction and a $4\times$ reduction over uncompressed FP4 keys (Figure~\ref{fig:design-layout}, top). The scan thus touches a quarter as many keys and fewer bytes per key. Once compressed, the full index keys of active sessions stay resident in HBM, so selection never reads them from SSDs, avoiding I/O latency that the selection window could not hide.

\subsection{One Selected Block, One SSD Read}
\label{sec:attn-page}

\begin{figure}[t]
\centering
\includegraphics[width=\figw{0.76}]{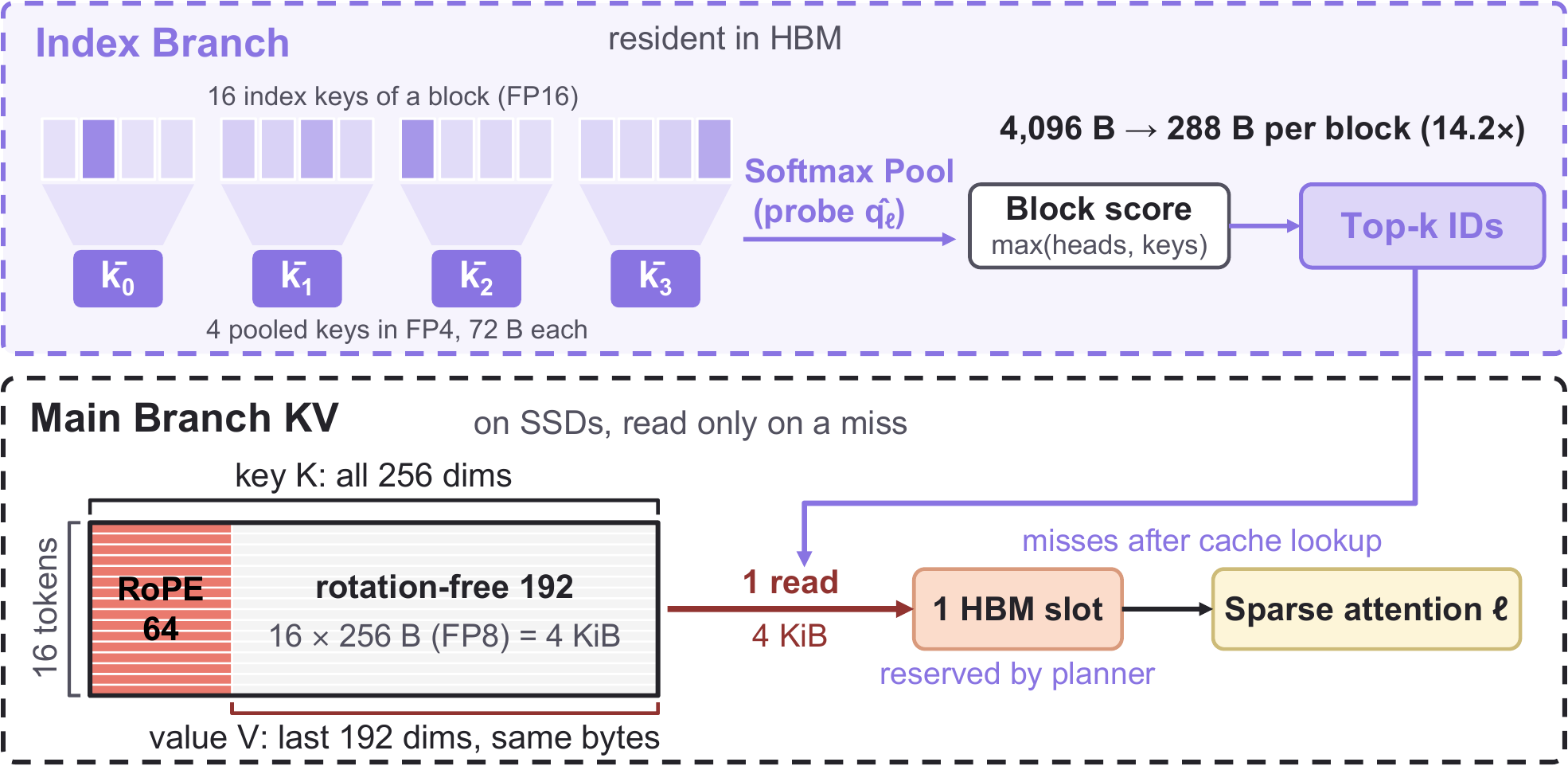}
\caption{One 16-token block on the read path. The pooled index selects blocks from HBM; a selected block missing from HBM costs one 4\,KiB read.}
\label{fig:design-layout}
\end{figure}

The fetch window must absorb every miss, so the unit of selection should be exactly the unit that SSDs serve efficiently. A 2\,KiB read and a 4\,KiB read take nearly the same time (Observation~1), which favors filling a page with useful KV while avoiding coarse extents that fetch unselected neighbors.

\noindent\textbf{Shared keys and values.} The Main Branch adopts a shared-KV MQA architecture in which all 128 query heads share a single 256-dimensional stored vector per token: RoPE is applied to the first 64 dimensions for the key, while the remaining 192 rotation-free dimensions are reused directly as the value without separate storage or inverse rotation (Figure~\ref{fig:design-layout}, bottom).

\noindent\textbf{Page-aligned payloads.} With FP8 storage, a 16-token block occupies $16\times256=4{,}096$ bytes, and the model, the cache, and the transport use the same unit: one missing block is one aligned 4\,KiB SSD read and one HBM slot (Figure~\ref{fig:design-layout}, bottom). The sink and local blocks, including the partially filled tail block, stay pinned in HBM, so only selected historical blocks can miss. The small unit does not sacrifice reuse: the sparse kernel streams each query's selected blocks through on-chip memory, so all 128 heads reuse every loaded block.

\subsection{Training and Adapting the Model}
\label{sec:arch-train}

Lookahead alters the indexer's input distribution and index compression reduces its candidate keys, yet neither modification requires training \model from scratch. Instead, we adapt an intermediate checkpoint via continued training in two stages---first enabling 2-layer lookahead and then enabling $4\times$ Softmax Pool---while retaining existing optimizer states and learning-rate schedules. Section~\ref{sec:eval-quality} evaluates training-free sensitivity, adaptation recovery, and post-SFT downstream quality.

\noindent\textbf{Lookahead adaptation and gradient isolation.} Each offloaded layer~$\ell$ detaches the pre-MoE residual state~$x^{\mathrm{pre}}_{\ell-2}$ before feeding it through layer~$\ell$'s shared attention-input RMSNorm into the Index Branch (Equation~\ref{eq:early-selection}, Figure~\ref{fig:arch-lookahead}). During training, the Index Branch loss likewise produces no gradients with respect to layer~$\ell$'s shared RMSNorm weights, keeping all indexer updates confined to the Index Branch without perturbing the Main Branch backbone. To recover block-selection accuracy under lookahead, the Index Branch uses a training-only KL divergence loss that aligns its multi-head scoring distribution over selected tokens with the detached, group-averaged attention distribution of the Main Branch (see~\citet{msa2_2026} for cross-head scale alignment and the full objective).

\noindent\textbf{Learned index compression.} For $4\times$ Softmax Pool (Equation~\ref{eq:softmax-pool}, Figure~\ref{fig:design-layout}, top), we initialize the learnable probe~$\hat q_\ell$ offline to the calibration mean of index queries across tokens and index heads so that initial pooling weights align with expected query sensitivity, and then jointly optimize $\hat q_\ell$ with the Index Branch under a window-level KL distillation loss. Specifically, to construct the window-level supervision target, the detached Main Branch teacher first computes its token-level group-averaged attention probabilities and then sums the probabilities of the four tokens within each pooling window. The compressed Index Branch scores the corresponding pooled keys~$\bar k_i$ to form its window-level student distribution, and the KL divergence loss aligns this compressed student distribution with the window-summed teacher distribution. Finally, because four-token pooling inside the local block containing the current query can aggregate keys from future positions, this local block is excluded from both the teacher and student KL targets to preserve causality.

\section{\sysname Cache Planner}
\label{sec:planner}

Lookahead sets when a layer's reads may start, but the fetch window of Equation~\ref{eq:stage-windows} stays one layer long at every context length. The planner therefore pursues two goals: a higher average hit rate, which cuts total SSD traffic, and a higher hit rate in the worst layer, whose misses, summed over the GPU's batch, must still fit in one window. We count each selected historical block once: a request's hit rate for a layer and step is the fraction of its distinct Top-$k$ blocks, merged across its speculative query tokens, that are already in HBM.

\subsection{Raising Mean and Worst-Layer Hits}
\label{sec:system-cache}

\noindent\textbf{Selections repeat within and across steps.}
We replay per-layer Top-$k$ selections from 1,533 production decode traces of \sysname (64K--512K+ token histories). Eight speculative query tokens, each selecting 128 blocks, give each request 1,024 block selections per layer and step, yet on average these land on only 294--311 distinct blocks across history lengths from 64K to beyond 512K. The next step reselects about two-thirds of them. A small, slowly changing working set thus lets a bounded HBM cache absorb most reads.

\begin{figure}[t]
\centering
\includegraphics[width=\figw{0.72}]{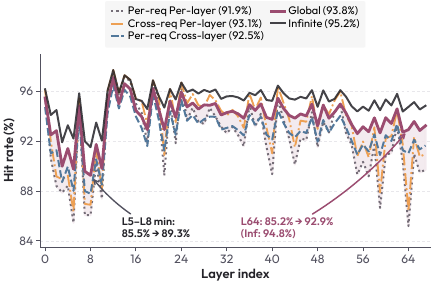}
\caption{Per-layer hit rate under four exact-LRU pooling scopes and an infinite cache at $Q=32$K tokens per request per layer (64 concurrent mixed-length requests past decode step 40, mean of three request orders; legend shows mean hit rates). At $Q\geq48$K, the global pool matches the infinite cache.}
\label{fig:planner-layer-sharing}
\end{figure}

\noindent\textbf{Misses are skewed across layers and requests.}
Let the quota $Q$ be a request's average cache share per layer, in tokens. With isolated partitions per request and layer at $Q=32$K, the worst layer misses about twice as often as the average and six times as often as the coldest. The worst layers form two valleys in Figure~\ref{fig:planner-layer-sharing}, layers 5--8 (L5--L8) and layer 64 (L64), and which is deeper shifts with $Q$ and context length. Requests are uneven too: new or short requests leave part of their partitions idle while long ones thrash.

\noindent\textbf{Pooling scopes.}
Replaying 64 concurrent mixed-length requests (replacing each as it finishes), we compare four exact-LRU scopes of equal total capacity: per-request per-layer (isolated partitions), cross-request per-layer, per-request cross-layer, and global (one pool for all requests and layers). A cache that never evicts bounds any on-demand policy.

Figure~\ref{fig:planner-layer-sharing} shows that the two single-axis scopes fix different problems. Cross-request pooling moves idle slots from new and short requests to long ones and raises the average hit rate more than cross-layer pooling, but concurrent requests share the same hot layers, so the valleys barely move. Cross-layer pooling lifts the valleys by moving slots from cold to hot layers, but strands other requests' idle slots. The global pool does both: its worst layer rises from 85.2\% to 89.3\%. Summed over all 64 active requests, the busiest layer of a step reads 3.1K blocks on average (4.3K at P99), 30\% fewer than isolated partitions and fewer than isolated partitions read with twice the HBM. Cross-layer pooling supplies most of this drop (24\%); pooling across requests adds the rest and 1.2 percentage points of average hit rate. The remaining valley is not a capacity problem: even an infinite cache bottoms out at 91.5\% in L5--L8 due to first-touch misses that only preloading can remove (Section~\ref{sec:planner-warmup}), and the fetch window must absorb them.

\noindent\textbf{Design: one exact-LRU pool per GPU.}
\sysname places all HBM left on a decode GPU after weights, runtime buffers, the compressed index, and layers 0--1's KV into one exact-LRU pool shared by all offloaded layers and requests, with no partitions. The payoff is capacity rather than latency: cutting the quota over fivefold raises step time by at most 1.7\%, and the global pool reads 1--10\% less than per-request pools (\emph{request-local} in Section~\ref{sec:eval-ablation}). One pool also needs no partition sizing as requests arrive and leave, and requests sharing a prefix share its cached blocks, a gain the replay omits.

\subsection{Planning One Layer}
\label{sec:planner-plan}

For each offloaded layer, the planner turns the batch's selections into a block table for attention, write locations for new tokens, and a miss list for the I/O engine (Figure~\ref{fig:overview}, step~\ding{184}). Exactness is what makes eviction safe without per-slot pins (below), but a per-slot linked list over millions of slots is pointer chasing. \sysname instead keeps slots in a list of 256-slot descriptors held in cold-to-hot order. A plan moves a layer's hits to the hot end and claims cold slots for its misses in parallel, keeping recency exact across plans. Descriptors left sparse are compacted into a second buffer, which then becomes the live order. Each cached block records its history's generation; freeing a history increments that counter, invalidating all its blocks in $O(1)$ as their slots age out at the cold end.

Planning runs in three GPU stages. \emph{Resolve} deduplicates selections across speculative query tokens and across requests sharing a prefix. \emph{Access} serves pinned blocks directly and, in one parallel pass, moves hits to the hot end and claims a cold slot for every miss. \emph{Emit} writes the block table and one storage read per distinct miss. The I/O engine thus never chooses a cache slot, and \texttt{finish} moves each page from staging into its reserved slot (Figure~\ref{fig:overview}, steps~\ding{187}--\ding{188}). A ring of three block tables---one executing and up to two planned ahead---keeps planning inside the device execution graph (Section~\ref{sec:system-protocol}).

The planner runs on a side stream beside layer $\ell-2$'s MoE once layer $\ell$'s Top-$k$ is ready, so its cost counts toward $T^{\mathrm{sel}}_\ell$. Plans run in consumption order, so at most two planned layers await attention. Sink and local blocks, blocks awaiting writeback, and slots lent to warm-up (Section~\ref{sec:planner-warmup}) leave the LRU chain until released. Blocks being read or awaiting attention stay in the chain, protected by exact recency order: each plan moves its blocks to the hot end, and the pool reserves room for two layers' worst-case working sets, so cold-end eviction cannot reach them and needs no per-slot check.

\subsection{Warming the Cache from Prefill}
\label{sec:planner-warmup}

\begin{figure}[t]
\centering
\includegraphics[width=\figw{0.75}]{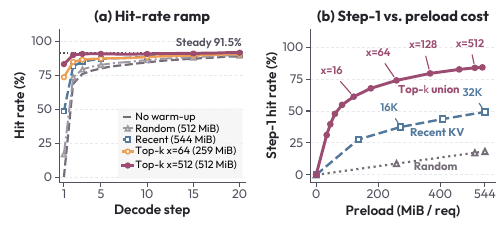}
\caption{Cache warm-up at $Q=32$K, each request replayed alone with isolated partitions; preloads are capped at 2,048 blocks (8\,MiB) per layer (544\,MiB per request across 68 layers). \textbf{(a)}~Hit rate over the first 20 decode steps (requests with $\geq$60 steps). \textbf{(b)}~Step-1 hit rate versus preload volume across all requests; Top-$k$ union points vary the trailing prefill tokens $x$ from $1$ to $1{,}024$.}
\label{fig:planner-warmup}
\end{figure}

\noindent\textbf{Cold start.}
A request arriving from prefill starts with a cold decode cache: its first decode step misses every selected historical block and reads about $12\times$ as much as a steady-state step at $Q=32$K. The hit rate jumps on step~2 but then climbs slowly and still trails steady state after 20 steps (Figure~\ref{fig:planner-warmup}(a)). Decode lengths vary widely and many turns are short, so the per-request average hit rate over a turn is only 81.6\%, versus 91.5\% in steady state.

\noindent\textbf{Warm-up strategies.}
We compare three ways to seed a $Q=32$K cache before step~1 against no warm-up, capping every preload at the 2,048-block per-layer quota (544\,MiB): random historical blocks, the most recent contiguous KV, and the union of blocks selected by prefill's last $x$ tokens. Random blocks barely help (18\% on step~1 even when filling the entire cache). Recent KV helps more but fades as context grows: a 16K-token tail hits 40\% at step~1 for 128K--192K histories but drops to 30\% beyond 512K, and filling all 32K tokens reaches only 49\%. Prefill's own selections find salient blocks wherever they lie: at about the same preload volume as 16K recent KV, the 64-token union doubles the step-1 hit rate to 74\% (staying above 71\% past 512K), and the 512-token union---capped to 512\,MiB, less than 32K recent KV---reaches 84\% on step~1 and 90\% on step~2, nearly removing the ramp (Figure~\ref{fig:planner-warmup}).

\noindent\textbf{Design: best-effort tail warm-up.}
Let $L_{\mathrm{ext}}$ count the prompt tokens that prefill computes rather than reuses from the prefix cache. \sysname warms the cache with the blocks selected by the last $\min(L_{\mathrm{ext}}, 512)$ prompt tokens, capped at the per-layer quota (2,048 blocks at $Q=32$K); a 1,024-token tail adds under 0.4 percentage points of step-1 hit rate under this cap. A per-layer kernel records, for each block, the last such token that selected it (\texttt{atomicMax}), and prefill keeps the most recently selected blocks. Before the request joins a decode batch, prefill writes them from its HBM over RDMA into slots lent from the cold end of the decode GPU's pool. Between two decode steps, decode installs the blocks at the hot end, deduplicates blocks that other requests already cache, and returns unused or stale slots to the cold end.

When $L_{\mathrm{ext}}$ is short, as after a brief follow-up or tool output, prefill uses whatever tail it has, so selections over cached prefixes need never be stored or recomputed. Even a 16-token tail raises the step-1 hit rate to 61\%---well above filling all 32K tokens with recent KV (49\%) at under a quarter of the preload volume---while adding only 4\% to the total bytes moved. The full 512-token tail lifts the per-request hit rate from 81.6\% to 90.5\% and cuts decode-time SSD reads by 25\%, trading them for a 512\,MiB GPU-to-GPU RDMA transfer per request that completes before the first decode step, outside every fetch window.

\section{GPU-Driven Access Across Nodes}
\label{sec:system}

After planning, each offloaded layer hands the I/O engine a batch of 4\,KiB reads with known LBAs and reserved HBM cache slots, spread across local and remote SSDs. The fetch window in Equation~\ref{eq:stage-windows} and the serving runtime's scheduling model impose three requirements on the I/O engine:

\noindent $\bullet$ \emph{Bounded cross-node batch latency.}
The per-read cost must be small enough for the whole batch, including its slowest remote read, to complete within layer $\ell-1$; a CPU relay at either endpoint adds software coordination to every read and saturates under small random I/O (Observation~1).

\noindent $\bullet$ \emph{No GPU compute contention while reads are in flight.}
The batch must not consume the GPU resources that layer $\ell-1$ is using while its reads are in flight.

\noindent $\bullet$ \emph{Direct GPU initiation inside the device execution graph.}
The GPU must initiate each layer's reads directly from the miss list produced on the device, so that I/O submission can run inside the captured execution graph. If the CPU had to wait for this list before submitting the reads, that per-layer synchronization would put the host on the decode critical path and limit its ability to schedule the next batch while the GPU executes the current one.

The engine meets these requirements by letting the serving GPU drive remote NVMe queues directly and by splitting each batch into a submission kernel and a completion kernel.

\subsection{GPU-Driven NVMe Queues}
\label{sec:system-hlink}

\noindent\textbf{A CPU-free data path.} To remove the host CPU bottleneck for small random reads shown in Figure~\ref{fig:moti-io}(b), the serving GPU directly initiates every SSD read and write on the I/O data path. For cross-node I/O, the engine uses only standard one-sided RDMA reads and writes to access remote NVMe queues, ring doorbells, and transfer KV blocks.
During setup, a storage-side kernel module creates NVMe submission and completion queues (SQ/CQ), with one 4\,KiB staging slot per SQ entry. For each queue pair, the module exposes five RDMA regions covering the SQ, the CQ, the staging buffer, and the SQ-tail and CQ-head doorbells (Figure~\ref{fig:design-transport}). Each doorbell region covers only its four-byte register. The staging buffer resides in pinned host memory or in the HBM of a storage-node GPU. Its size is set by the queues, not by history: a depth-256 queue needs 1\,MiB of payload slots plus 20\,KiB for its SQ and CQ.
The serving GPU drives its RNIC through a device networking interface to write commands to the remote SQ. Its subsequent RDMA write to the SQ-tail doorbell reaches the SSD controller as a PCIe peer-to-peer register write, prompting the SSD controller to fetch and execute the queued read or write commands. This path requires no remote CPU polling loop, software target, or CPU relay. CPUs handle only initialization, registration, and recovery. Neither endpoint requires CPU intervention for SSD reads or writes on the data path.

\noindent\textbf{Exclusive queues, striped blocks.} Each GPU owns dedicated NVMe queue pairs on the SSDs it accesses, so it can submit requests and allocate staging slots independently. GPUs and storage nodes therefore progress concurrently, and adding storage nodes adds capacity without a CPU relay. To balance read and write load, we stripe KV blocks across SSDs in 4\,KiB units, so a layer's miss batch spreads over many drives and no single SSD sets its completion time. The I/O engine groups cache misses by destination SSD. It submits each group through the GPU's dedicated queues on that drive.

\subsection{Issue Early, Finish Before Use}
\label{sec:system-protocol}
\begin{figure}[t]
\centering
\includegraphics[width=\figw{0.70}]{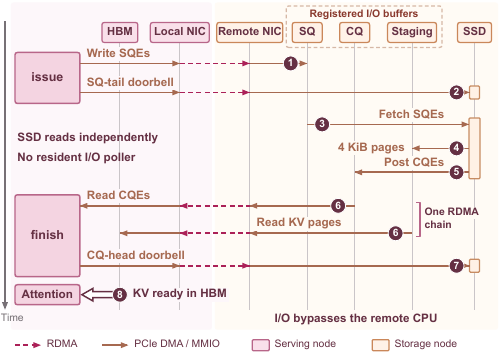}
\caption{Asynchronous I/O between a serving GPU and a remote SSD. \emph{Submit}, the \texttt{issue} kernel, writes the commands and the SQ-tail doorbell over RDMA (\ding{182}--\ding{183}); the SSD then executes the reads on its own (\ding{184}--\ding{186}). \emph{Complete}, the \texttt{finish} kernel, fetches completions and pages in one RDMA chain and acknowledges them (\ding{187}--\ding{188}) before attention uses the KV in HBM (\ding{189}).}
\label{fig:design-transport}
\end{figure}

Lookahead tells the engine each batch a full layer before attention needs it. The engine exploits this lead time with two choices motivated by Observation~1: batch reads to amortize remote coordination, and release GPU resources between submission and completion, so that the reads overlap layer $\ell-1$ instead of competing with it. It implements them with separate \texttt{issue} and \texttt{finish} kernels (Figure~\ref{fig:design-transport}).

\noindent\textbf{\texttt{issue}: publish commands in order.} At each decode step, the GPU batches reads for each offloaded layer’s missing KV blocks by destination queue. For each distinct missing block, GPU threads construct a 64-byte NVMe command that specifies the starting LBA of the 4\,KiB read and the DMA address of its staging slot (Figure~\ref{fig:design-transport}, steps~\ding{182}--\ding{183}). The GPU posts one chain of RDMA work requests: a write of the commands at the remote SQ tail, an eight-byte read of the SQ region, and a fenced write to the SQ-tail doorbell. The readback and fence order SQ visibility before the doorbell; \texttt{issue} then returns with reads in flight.

\noindent\textbf{\texttt{finish}: completion, then data.} Near the consuming layer, \texttt{finish} posts a second chain that reads outstanding CQ entries and, with fenced reads, moves pending pages from staging into their reserved HBM slots, saving a round trip (step~\ding{187}). It matches entries by command ID, phase, and status. The SSD publishes a completion after writing its data; the transport validates that completion and the corresponding page's visibility before exposing it to attention. One CQ-head doorbell write then recycles the batch (step~\ding{188}), and attention waits until every queue serving the layer is ready.

\noindent\textbf{No resident polling.} The serving execution graph schedules \texttt{issue} and \texttt{finish} as separate kernels. Once \texttt{issue} submits the batch and returns, the SSD services the reads autonomously, freeing the serving GPU's processors for model computation without polling during that interval. If the reads on a queue have completed by the time \texttt{finish} runs, the fused completion path retrieves the completion entries and data pages in a single RDMA work-request chain. Otherwise, \texttt{finish} waits for the outstanding reads before making the batch available to attention.

\noindent\textbf{GPU-only initiation keeps I/O inside the graph.} 
GPU kernels drive the read path from command construction through doorbell writes and completion validation, allowing the serving runtime to capture I/O alongside model computation in a device execution graph. For each offloaded layer, the planner writes the missing block IDs, their LBAs, and their destination slots to device memory. The \texttt{issue} kernel reads these values directly, so the host need not supply them as launch parameters. The runtime can therefore replay the same graph across decode steps as the miss count varies, without host callbacks, device-to-host copies of the miss list, or per-layer graph breaks. With CPU-initiated I/O, whether through a local I/O stack or a storage-node CPU proxy, the host must obtain each layer's miss list before submitting its reads. This dependency requires GPU--host synchronization at each offloaded layer and splits the decode step into per-layer launches.

\noindent\textbf{Compatibility with asynchronous serving.} Keeping the host off the per-layer path also preserves the asynchronous, overlapped CPU scheduling that modern serving engines use to hide host overhead. Since the CPU never waits for KV reads, it can prepare and launch the next step's batch, scheduling decisions, and post-processing while the GPU executes the current step, and the KV reads of every offloaded layer proceed within the GPU's timeline. With CPU-initiated I/O, the host would rejoin the critical path once per layer, and the scheduler could no longer run ahead of the device.

\noindent\textbf{Writes reuse the protocol.}
\label{sec:system-lifecycle}
After a layer completes, its finished 16-token blocks are written to SSDs through the same submit chain as a read, with the payload uploaded to the staging slot at the head of the chain, so the fenced readback also orders the payload before the doorbell. Writes use low-priority queues separate from critical-path reads, with bounded outstanding writes, so they never compete for the fetch window; the incomplete tail block stays pinned in HBM. Each write is issued with FUA (force unit access) and completes only after a valid NVMe completion.

\section{Evaluation}
\label{sec:eval}

We evaluate \sysname on \model with recorded agentic sessions. Our evaluation asks whether \sysname preserves HBM-level latency while SSDs expand KV capacity, and whether that capacity lets the same GPUs serve more sessions at higher throughput. Section~\ref{sec:eval-e2e} evaluates end-to-end serving, Section~\ref{sec:eval-ablation} isolates cache and fetch-schedule choices, and Sections~\ref{sec:eval-quality}--\ref{sec:eval-remote} examine model quality and SSD access.

\subsection{Experimental Setup }
\label{sec:eval-setup}

\noindent\textbf{Deployment.} Prefill and decode run on separate instances across a multi-node cluster: three prefill instances pipeline \model, and one decode instance spans 16 data-parallel attention ranks with expert-parallel MoE. A five-layer draft model proposes seven tokens per step. All systems use the same 90\% of GPU HBM for weights and KV. History resides on 32 SSDs across four nodes, accessed at queue depth 1,024 with round-robin arbitration.

\noindent\textbf{Agent workload.} We replay 429 DeepSWE sessions (51,225 requests) in closed loop with ten replicas of each: a session issues its next turn after the recorded think time, and the server emits the recorded output tokens. On average, a request's 114.4K-token prompt consists of 113.8K tokens of session history plus 0.65K new input tokens, and the request generates 0.77K output tokens. Speculative acceptance is simulated identically for all systems: each draft token is accepted with probability 0.8 until the first rejection, 4.16 tokens per decode step on average.

\noindent\textbf{Baselines and metrics.} Table~\ref{tab:eval-baselines} lists the baselines. All-HBM keeps every history in HBM; HiCache~\cite{hicache2025}, SGLang's hierarchical KV cache, keeps them in host DRAM between turns. \sysname (DRAM) isolates the storage tier: it replaces the SSD pool with a 1.4\,TB pinned host-memory store on each decode node and reads misses with GPU copy kernels, as HiSparse~\cite{hisparse2026} does, but keeps \sysname's lookahead and cache. It is thus a stronger DRAM baseline than HiSparse itself, which fetches each layer's misses only after that layer's own selection and gives each layer a fixed cache partition (Section~\ref{sec:eval-ablation}). All baselines use the same adapted model as \sysname, with Janus running under its two-pass speculative-prefetch and corrective-read schedule (Section~\ref{sec:eval-ablation}). We report output throughput, median and tail time per output token (TPOT), and read stall, the share of decode time spent waiting for KV reads, and summarize each system by the highest throughput it sustains under a median-TPOT target.

\begin{table}[t]
\centering\small
\caption{Baselines and comparison goals.}
\label{tab:eval-baselines}
\setlength{\tabcolsep}{3pt}
\renewcommand{\arraystretch}{1.12}%
\subfigbox{0.72}{%
\begin{tabular*}{\linewidth}{@{\extracolsep{\fill}}lll@{}}\toprule
\textbf{Method} & \textbf{KV tier} & \textbf{Comparison goal}\\\midrule
All-HBM & HBM & Latency gap\\
HiCache~\cite{hicache2025} & HBM + DRAM & Session KV cache\\
HiSparse~\cite{hisparse2026}\textsuperscript{$\dagger$} & Host DRAM & DRAM vs.\ SSD tier\\
Janus~\cite{janus2026} & SSD & Latency / throughput\\
\sysname & SSD & Full co-design\\\bottomrule
\end{tabular*}
\par\smallskip\raggedright\footnotesize\textsuperscript{$\dagger$}Run as \sysname (DRAM).}
\end{table}

\begin{figure*}[t]
\centering
\input{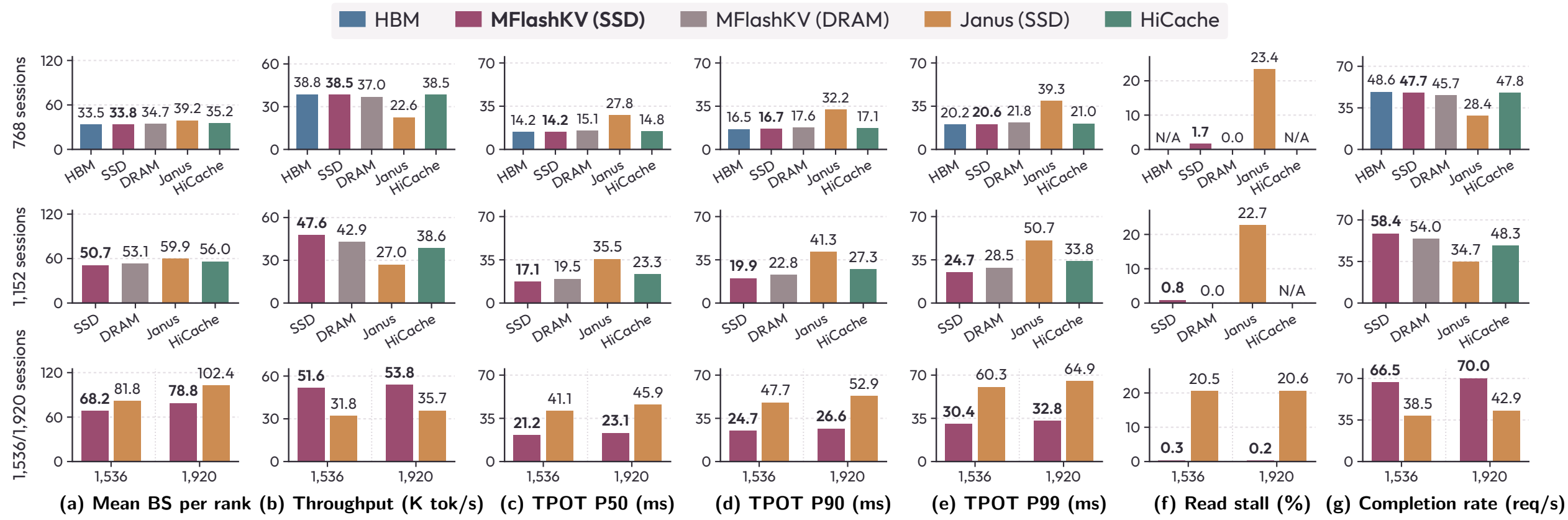}
\caption{End-to-end metrics at 768, 1,152, 1,536, and 1,920 concurrent sessions. The bottom row groups the SSD and Janus bars by session count. Mean BS counts active decoding requests per rank. TPOT percentiles are computed across requests. Each metric uses the same scale across rows. N/A denotes unavailable read-stall measurements for HBM and HiCache.}
\label{fig:eval-e2e-metrics}
\end{figure*}

\subsection{End-to-End Serving Performance}
\label{sec:eval-e2e}

We raise the number of concurrent sessions until the KV of running requests outgrows each tier in turn: at 768 sessions it fits in HBM, at 1,152 it exceeds HBM and fills host DRAM, and beyond that only SSD can hold it. Figure~\ref{fig:eval-e2e-metrics} reports end-to-end metrics at each session count. Table~\ref{tab:eval-slo} condenses them into the highest throughput each system sustains under a TPOT target: at a 25\,ms median TPOT, \sysname achieves $1.25\times$, $1.39\times$, and $1.39\times$ the highest qualifying throughput of \sysname (DRAM), HiCache, and all-HBM, respectively, while Janus meets the target at no load.

\begin{table}[t]
\centering\small
\caption{Highest measured output throughput (K tokens/s) under a median-TPOT target, and what bounds it. \sysname is bounded only by the largest load we ran.}
\label{tab:eval-slo}
\setlength{\tabcolsep}{4pt}
\renewcommand{\arraystretch}{1.12}%
\begin{tabular*}{\figw{0.72}}{@{\extracolsep{\fill}}lrrl@{}}\toprule
\textbf{System} & \textbf{$\leq$20\,ms} & \textbf{$\leq$25\,ms} & \textbf{Bounded by}\\\midrule
All-HBM & 38.8 & 38.8 & HBM capacity\\
HiCache & 38.5 & 38.6 & Step time\\
\sysname (DRAM) & 42.9 & 42.9 & DRAM capacity\\
Janus & -- & -- & Read stalls\\
\sysname & \textbf{47.6} & \textbf{53.8} & --\\\bottomrule
\end{tabular*}
\end{table}

\noindent\textbf{While KV fits in HBM, offloading costs little.}
At 768 sessions, \sysname reaches 99.3\% of all-HBM throughput (38.5K versus 38.8K tokens/s). \sysname{} (DRAM) delivers comparable throughput at 37.0K tokens/s.
Lookahead leaves \sysname waiting on reads for only 1.7\% of decode time. Janus, on the same SSDs, waits for 23.4\%: blocks its predictor misses are fetched only after the exact selection, on the critical path. \sysname therefore delivers $1.71\times$ its throughput at 48.9\% lower median TPOT. Janus keeps more requests active per rank (Figure~\ref{fig:eval-e2e-metrics}(a)) only because, in closed loop, slower decoding leaves each request in the batch longer.

\noindent\textbf{Beyond HBM, capacity becomes throughput.} At 1,152 sessions, the histories resident on each decode rank (about 7.7M tokens) exceed its 5.45M-token HBM pool, which holds about 48 requests of mean length (114K tokens). All-HBM collapses: evicted histories must be recomputed on their next turn, prefill saturates, and throughput falls to 2.1K tokens/s. HiCache instead restores evicted histories from host DRAM before their next turn, copying 29.9\,TB (about 3.1\,GB/s per rank) over the 600\,s window. Its batch grows $1.6\times$ (to 56.0 requests per rank), but its median TPOT grows $1.58\times$ (to 23.3\,ms), so its throughput stays at 38.6K tokens/s. 

\sysname, by contrast, keeps only each request's active working set in HBM: its batch grows $1.50\times$ (to 50.7 requests per rank) while its median TPOT rises by only $20.3\%$ (to 17.1\,ms), lifting output throughput by 23.6\% to 47.6K tokens/s with just a 0.8\% read stall.

At the same load, \sysname (DRAM) delivers 42.9K tokens/s and fills each decode node's 1.4\,TB KV store.
Each node manages its DRAM store independently, with no pooling across nodes. Routing a session's next turn to a different node can therefore leave the same KV prefix cached on both nodes, reducing the capacity available for other sessions. To reuse the cached prefix, the scheduler strongly favors the node that already holds it.
This preference can leave some decode DP ranks more heavily loaded than others. With the shared disaggregated SSD pool, any decode rank can fetch that history, giving the scheduler more freedom to balance work across ranks. The throughput advantage also translates into more completed agent turns. At 1,152 sessions, \sysname completes 58.4 requests/s, compared with 54.0 for \sysname (DRAM) and 48.3 for HiCache (Figure~\ref{fig:eval-e2e-metrics}(g)).

\begin{figure}[t]
\centering
\subfigbox{0.75}{\input{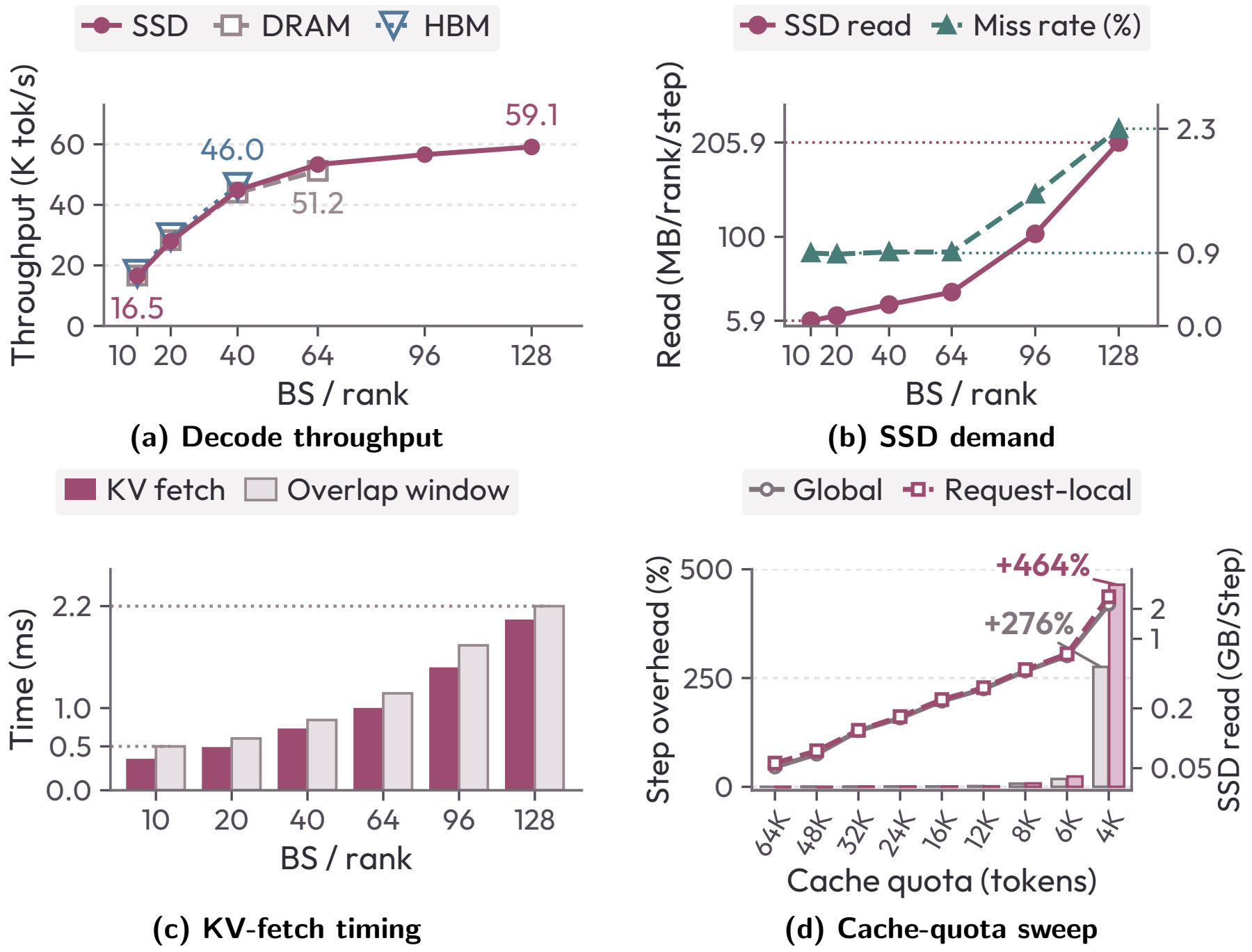}}
\caption{Fixed-batch decoding. 
\textbf{(a)}~Throughput of \sysname, \sysname (DRAM), and all-HBM. \textbf{(b)}~SSD read volume (left) and deduplicated miss rate (right). 
\textbf{(c)}~KV-fetch time and available compute window at layer~32.
\textbf{(d)}~Step-time overhead relative to global LRU at $Q=64$K (77.8\,ms; bars) and SSD read volume including the cold start (lines).}
\label{fig:eval-decode-batch}
\end{figure}

\noindent\textbf{Beyond DRAM, only SSD scales.} 
From 1,152 to 1,920 concurrent sessions, \sysname's mean decode batch
size grows to 78.8 requests per rank, and its output throughput rises
by 13\% to 53.8K tokens/s. Throughput increases by only 4\% from
1,536 to 1,920 sessions, consistent with the diminishing returns at
larger batch sizes in Figure~\ref{fig:eval-decode-batch}(a).

Larger decode batches also give \sysname more time to overlap
KV reads with computation. For the earliest offloaded layers, KV reads overlap with the relatively short computation of the preceding dense layers. Smaller decode batches shorten this window further, while even a small read batch incurs submission, SSD service, and completion latency. As a result, a layer can still be waiting for KV when it is ready to compute attention. As the batch grows, more of this latency is hidden: KV read stalls fall from 0.8\% of decode rank time at 1,152 sessions to 0.3\% at 1,536 and 0.2\% at 1,920.

Janus must fetch blocks missed by its predictor after the final
selection, leaving those reads on the critical path. At both 1,536
and 1,920 sessions, it spends about 20\% of decode rank time waiting
for KV reads. At these loads, \sysname delivers 1.5--1.6$\times$ the
output throughput of Janus at about half its median TPOT. At 1,920
sessions, \sysname completes 70.0 requests/s versus 42.9 for Janus
($1.63\times$), despite having fewer active requests per decode rank
(Figure~\ref{fig:eval-e2e-metrics}(a,g)).

\noindent\textbf{Why SSDs keep up.} Fixing the number of requests per rank separates per-step cost from capacity (Figure~\ref{fig:eval-decode-batch}(a)). At equal batch, \sysname reaches 95.1--97.5\% of all-HBM throughput. It delivers throughput comparable to \sysname (DRAM) at 10 and 20 requests per rank and outperforms it by 1.9\% at 40 and 4.1\% at 64. SSD then admits batches DRAM cannot hold: at 128 requests per rank, \sysname delivers 59.1K tokens/s, 15.5\% above the best of \sysname (DRAM) (51.2K at 64). Reads grow with the batch, from 5.9 to 205.9\,MB per rank and step, as the deduplicated miss rate rises from under 0.9\% to 2.32\% (Figure~\ref{fig:eval-decode-batch}(b)), yet they still finish inside the lookahead window: at layer~32, the KV is ready 0.12--0.28\,ms before attention needs it at every batch size (Figure~\ref{fig:eval-decode-batch}(c)).

\subsection{Ablation Study}
\label{sec:eval-ablation}

We use the deployment of Section~\ref{sec:eval-setup} with speculative acceptance fixed at four tokens per step. Each decode rank serves 64 requests drawn from recorded agentic sessions (114K tokens on average), released together for 512 decode steps; we report the median step time across ranks.

\noindent\textbf{Cache quota.} Figure~\ref{fig:eval-decode-batch}(d) varies the cache quota $Q$, the cache tokens per request and offloaded layer, under two exact-LRU policies: global (Section~\ref{sec:system-cache}), which pools all requests' slots on a GPU, and request-local, which gives each request a private partition shared by its layers. From 64K to 12K, reads grow $6\times$ while step time rises by at most 1.7\%; it rises 7--8\% at 8K and 18--24\% at 6K. At 4K, the quota falls below the 294--311 distinct blocks selected per step (Section~\ref{sec:system-cache}), and step time grows $3.8$--$5.6\times$. The two policies differ by under one point down to 8K; request-local reads 1--10\% more because idle slots cannot move between requests.

\noindent\textbf{Why not per-layer LRU.} We do not evaluate a per-layer LRU, which gives each request and layer its own partition as HiSparse does~\cite{hisparse2026}, because it fails at the small quotas where pooling matters. An exact LRU cannot evict blocks that a pending plan selects, so each per-layer partition must fit its layer's distinct blocks of a step: up to 16.4K tokens per layer. A pooled partition needs only 0.7K per layer: it must hold every layer's sink and local blocks, but the worst-case selections of only the two layers in flight (2,844 blocks over 66 layers). Across 1,533 decode traces with 64K--512K-token histories, a request's busiest layer and step needs 9.2K tokens on average. At 8K, where both pooled policies stay within 8\% of the 64K step time, per-layer partitions would overflow on 85\% of traces.

\begin{figure*}[t]
\centering
\input{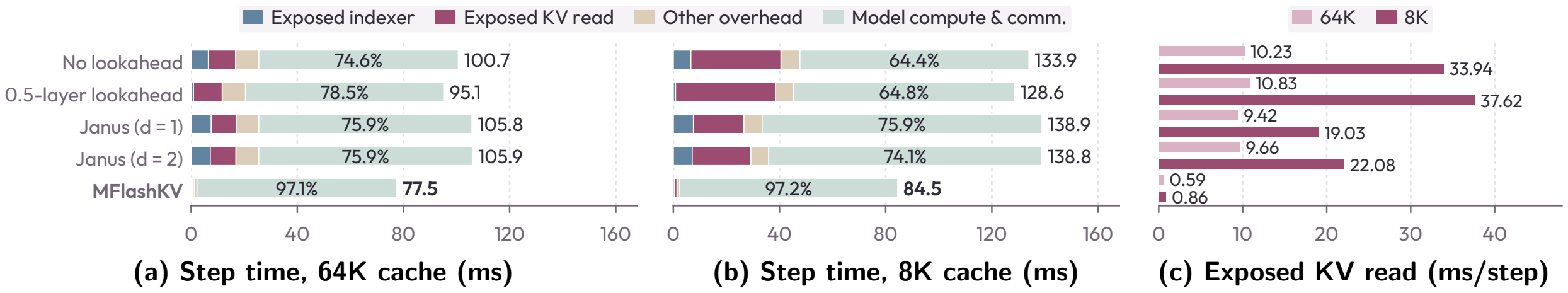}
\caption{
Decode-step time breakdown at 64K- and 8K-token cache quotas. In (a,b), bar ends give the median step time over all decode ranks, and gray segments show the share spent on model computation and communication. (c)~Exposed KV read time per step.}
\label{fig:eval-lookahead}
\end{figure*}

\noindent\textbf{Fetch schedules.} Figure~\ref{fig:eval-lookahead} keeps the selection $\mathcal{I}_\ell$ fixed and varies only when it is computed and fetched: just before layer $\ell$ (\emph{no lookahead}); with selection overlapped with the source MoE block but fetches inline (\emph{0.5-layer}); over the full 1.5-layer interval $A_\ell$ of Equation~\ref{eq:lookahead-interval} (\sysname); or with Janus-style prediction~\cite{janus2026} $d$ layers ahead plus corrective reads for what it missed (\emph{Janus}). \sysname hides 28--31\,ms of selection, planning, and reading per step behind model computation and leaves 2.2--2.4\,ms exposed (0.6--0.9\,ms in KV reads, Figure~\ref{fig:eval-lookahead}(c)). Without lookahead, the same work lies on the critical path and a step takes $1.30\times$ as long at 64K and $1.59\times$ at 8K. Overlapping selection alone recovers little ($1.23\times$, $1.52\times$): it removes 5.6\,ms of exposed indexing, but planning and reading still run inline, so fetching needs the intervening layer.

Janus is the slowest ($1.37\times$ at 64K and $1.64\times$ at 8K, alike for $d=1$ and $2$), for two reasons. First, its corrective pass (exact re-indexing, planning, and corrective reads) still sits on the critical path, exposing 25.5\,ms per step at 64K and 33.5--35.9\,ms at 8K, of which 9.4--9.7\,ms and 19.0--22.1\,ms are exposed KV reads (Figure~\ref{fig:eval-lookahead}(c)). Second, its predicted reads, about 70\% of its read bytes, run beside model kernels and slow them down. At 8K, attention takes $1.5\times$ as long and MoE kernels $1.3\times$, and ranks whose corrective reads finish early wait for the slowest one in MoE dispatch and combine. This is why Janus's model segment is longer, although it runs the same model. \sysname avoids both costs: attention consumes its early selection directly, and it reads only the blocks attention uses.

\subsection{Model Quality and Adaptation}
\label{sec:eval-quality}

\noindent\textbf{Setup and benchmarks.} We evaluate model quality on \model across three regimes matching the adaptation pipeline in Section~\ref{sec:arch-train}: (1)~\emph{training-free}, which applies lookahead, $4\times$ index compression, or both directly to an unadapted pre-trained checkpoint; (2)~\emph{continued training}, which adapts intermediate checkpoints to 2-layer pre-MoE lookahead (\texttt{2-M}) and $4\times$ Softmax Pool; and (3)~\emph{post-SFT}, which compares three fine-tuned variants under the same recipe---\textbf{Baseline} without lookahead or compression, \textbf{Lookahead} with 2-layer pre-MoE lookahead, and \textbf{\sysname}, which combines \textbf{Lookahead} with $4\times$ Softmax Pool. For pre-training and adaptation evaluations, we measure RULER~\cite{hsieh2024ruler}, LongBio~\cite{yang2025longbiobench}, MRCR~\cite{vodrahalli2024michelangelo,openai2025mrcr}, perplexity (PPL) on held-out agent trajectories, and SWE-bench Verified~\cite{jimenez2024swebench}. For post-SFT evaluation, we report accuracy on AIME~\cite{maa2025aime}, MMMU-Pro~\cite{yue2024mmmupro}, and DeepSWE~\cite{huang2026deepswe}. Additional model-level ablations and training analyses are detailed in MSA2~\cite{msa2_2026}.

\begin{table}[t]
\centering\footnotesize\tabfont
\caption{Training-free impact of lookahead and $4\times$ index compression on the same unadapted early 32K pre-training checkpoint (matching Observations~2 and~3), evaluated on RULER-32K EM~(\%), agent-trajectory PPL, and SWE-bench Verified~(\%). Lookahead tap points (\texttt{1-A}, \texttt{2-M}, and \texttt{2-A}) follow Figure~\ref{fig:moti-prefetch}; Softmax Pool uses offline query-mean probes~$\hat q_\ell$; and \texttt{2-M} + Softmax Pool is \sysname's selection design.}
\label{tab:eval-tf}
\setlength{\tabcolsep}{1.6pt}
\renewcommand{\arraystretch}{1.04}
\begin{tabular*}{\figw{0.82}}{@{\extracolsep{\fill}}lrrrrrrr@{}}
\toprule
& \multicolumn{5}{c}{\textbf{RULER-32K (EM \%)}} & & \\
\cmidrule(lr){2-6}
\textbf{Variant} & \textbf{MK} & \textbf{QA-1} & \textbf{QA-2} & \textbf{VT} & \textbf{CWE} & \textbf{PPL$\downarrow$} & \textbf{SWE} \\
\midrule
Baseline & \textbf{81.8} & \textbf{69.0} & 50.8 & 99.1 & \textbf{63.3} & \textbf{1.19568} & 24.75 \\
\midrule
\multicolumn{8}{@{}l}{\textit{Lookahead only}} \\
\hspace{0.6em}\texttt{1-A} & 74.8 & 66.4 & \textbf{51.0} & \textbf{99.2} & 58.1 & 1.19585 & 23.94 \\
\hspace{0.6em}\texttt{2-M} & 70.2 & 62.6 & 50.0 & 98.3 & 51.1 & 1.19599 & 24.95 \\
\hspace{0.6em}\texttt{2-A} & 70.0 & 61.8 & 50.2 & 98.6 & 53.3 & 1.19601 & \textbf{25.76} \\
\midrule
\multicolumn{8}{@{}l}{\textit{Index compression only ($4\times$)}} \\
\hspace{0.6em}AvgPool & 28.2 & 55.8 & 48.8 & 60.5 & 55.8 & 1.19661 & 24.34 \\
\hspace{0.6em}Softmax Pool & 53.2 & 64.8 & 48.0 & 90.2 & 54.2 & 1.19594 & 22.92 \\
\midrule
\multicolumn{8}{@{}l}{\textit{Combined}} \\
\hspace{0.6em}\texttt{2-M} Lookahead + Softmax Pool & 32.8 & 56.0 & 45.4 & 88.6 & 48.5 & 1.19638 & 24.54 \\
\bottomrule
\end{tabular*}
\end{table}

\noindent\textbf{Training-free sensitivity.} Table~\ref{tab:eval-tf} evaluates lookahead and index compression on the same unadapted early pre-training checkpoint, revealing three clear trends. First, lookahead alone leaves general language modeling, coding, and most long-context subtasks largely intact. Accuracy loss concentrates on selective retrieval tasks such as \texttt{MK} and \texttt{CWE} as selection moves further ahead, consistent with Observation~3. Second, index compression follows the same selective pattern while highlighting the value of query-aligned pooling: uniform $4\times$ AvgPool severely collapses retrieval and variable tracking as noted in Observation~2, whereas initializing $4\times$ Softmax Pool with offline query-mean probes~$\hat q_\ell$ avoids this collapse and keeps PPL, variable tracking, and the remaining subtasks at high accuracy, leaving only a moderate drop on multi-key retrieval. Third, enabling \texttt{2-M} lookahead and $4\times$ Softmax Pool together without retraining still preserves PPL and SWE-bench Verified, yet compounds the retrieval drop on \texttt{MK} and \texttt{CWE}. Taken together, the bounded single-component degradation enables smooth mid-training switching without restarting from scratch, while the compounded retrieval loss motivates staged continued training to restore full accuracy.

\begin{table}[t]
\centering\footnotesize\tabfont
\caption{Long-context benchmark recovery (\%) during staged mid-training switching on later long-context checkpoints, first enabling 2-layer pre-MoE lookahead (\texttt{2-M}) and subsequently enabling $4\times$ Softmax Pool. RULER-256K and RULER-512K report subtask averages. \emph{Initial} denotes the first evaluation after switching; \emph{Recovered} denotes the post-adaptation score.}
\label{tab:eval-recovery}
\setlength{\tabcolsep}{2.0pt}
\renewcommand{\arraystretch}{1.04}
\begin{tabular*}{\figw{0.80}}{@{\extracolsep{\fill}}llrrr@{}}
\toprule
\textbf{Adaptation} & \textbf{Benchmark} & \textbf{Pre-switch} & \textbf{Initial} & \textbf{Recovered} \\
\midrule
Lookahead (\texttt{2-M}) & RULER-32K \texttt{MK}  & 100.0 & 100.0 & 100.0 \\
                         & RULER-128K \texttt{MK} &  98.0 &  97.6 &  \textbf{99.8} \\
\midrule
Softmax Pool ($4\times$)  & RULER-256K avg  &  79.5 &  76.8 &  \textbf{79.9} \\
                         & RULER-512K avg  &  78.5 &  70.2 &  78.2 \\
                         & LongBio-512K           &  71.7 &  64.6 &  \textbf{72.1} \\
                         & MRCR-512K              &  10.5 &  11.0 &  10.8 \\
\bottomrule
\end{tabular*}
\end{table}

\noindent\textbf{Continued training and recovery.} Adapting \model midway through training requires no reset of optimizer states or learning-rate schedules. For both 2-layer pre-MoE lookahead and $4\times$ Softmax Pool (with offline query-mean initialization), LM loss remains continuous across the switch---matched-batch loss under lookahead differs by only 0.002---while the global gradient norm exhibits a brief spike as the Index Branch adapts before decaying back to its pre-switch level. Table~\ref{tab:eval-recovery} summarizes the corresponding long-context benchmark recovery across both mid-training switches on later long-context checkpoints. Under lookahead, RULER-32K \texttt{MK} stays saturated at 100.0\%, while RULER-128K \texttt{MK} dips slightly from 98.0\% to 97.6\% before climbing to 99.8\%. Under $4\times$ Softmax Pool, RULER-256K, RULER-512K, and LongBio-512K recover from their initial post-switch dip within ${\sim}420$B tokens to match or exceed pre-switch accuracy, while MRCR-512K remains stable throughout.

\begin{table}[t]
\centering\footnotesize\tabfont
\caption{Post-SFT accuracy~(\%) across reasoning, multimodal, and long-horizon coding benchmarks. \textbf{Lookahead}: 2-layer pre-MoE lookahead (\texttt{2-M}); \textbf{\sysname}: Lookahead plus $4\times$ Softmax Pool.}
\label{tab:eval-quality}
\setlength{\tabcolsep}{1.5pt}
\renewcommand{\arraystretch}{1.04}
\begin{tabular*}{\figw{0.86}}{@{\extracolsep{\fill}}lcrrr@{}}
\toprule
\textbf{Benchmark} & \textbf{Context (P50/P95)} & \textbf{Baseline} & \textbf{Lookahead Only} & \textbf{\sysname} \\
\midrule
AIME~\cite{maa2025aime}           & 6.5K / 58K   & 87.39 & \textbf{91.32} & 88.52 \\
MMMU-Pro~\cite{yue2024mmmupro}    & 2.9K / 25K   & 73.86 & \textbf{74.23} & 73.37 \\
DeepSWE~\cite{huang2026deepswe}   & 294K / 440K  & 40.22 & 40.22 & \textbf{43.48} \\
\bottomrule
\end{tabular*}
\end{table}

\noindent\textbf{Post-SFT quality.} Table~\ref{tab:eval-quality} evaluates downstream quality after supervised fine-tuning under an identical recipe across mathematical reasoning, multimodal understanding, and long-horizon software engineering. Across short- and medium-context benchmarks, both Lookahead and \sysname remain on par with Baseline, with \sysname staying within $-0.49$ to $+1.13$ percentage points on AIME and MMMU-Pro. Crucially, on DeepSWE, where multi-turn coding trajectories span hundreds of thousands of tokens and sparse block selection is heavily exercised, \sysname achieves the highest accuracy among the three variants, exceeding both Baseline and Lookahead by 3.26 percentage points. Overall, these results confirm that co-designing the model with 2-layer lookahead and $4\times$ Softmax Pool preserves end-to-end downstream capability across both general and long-context agentic workloads.

\subsection{GPU-Driven SSD Access and Scaling}
\label{sec:eval-remote}
\label{sec:eval-scaling}

\begin{figure}[t]
\centering
\subfigbox{0.72}{\input{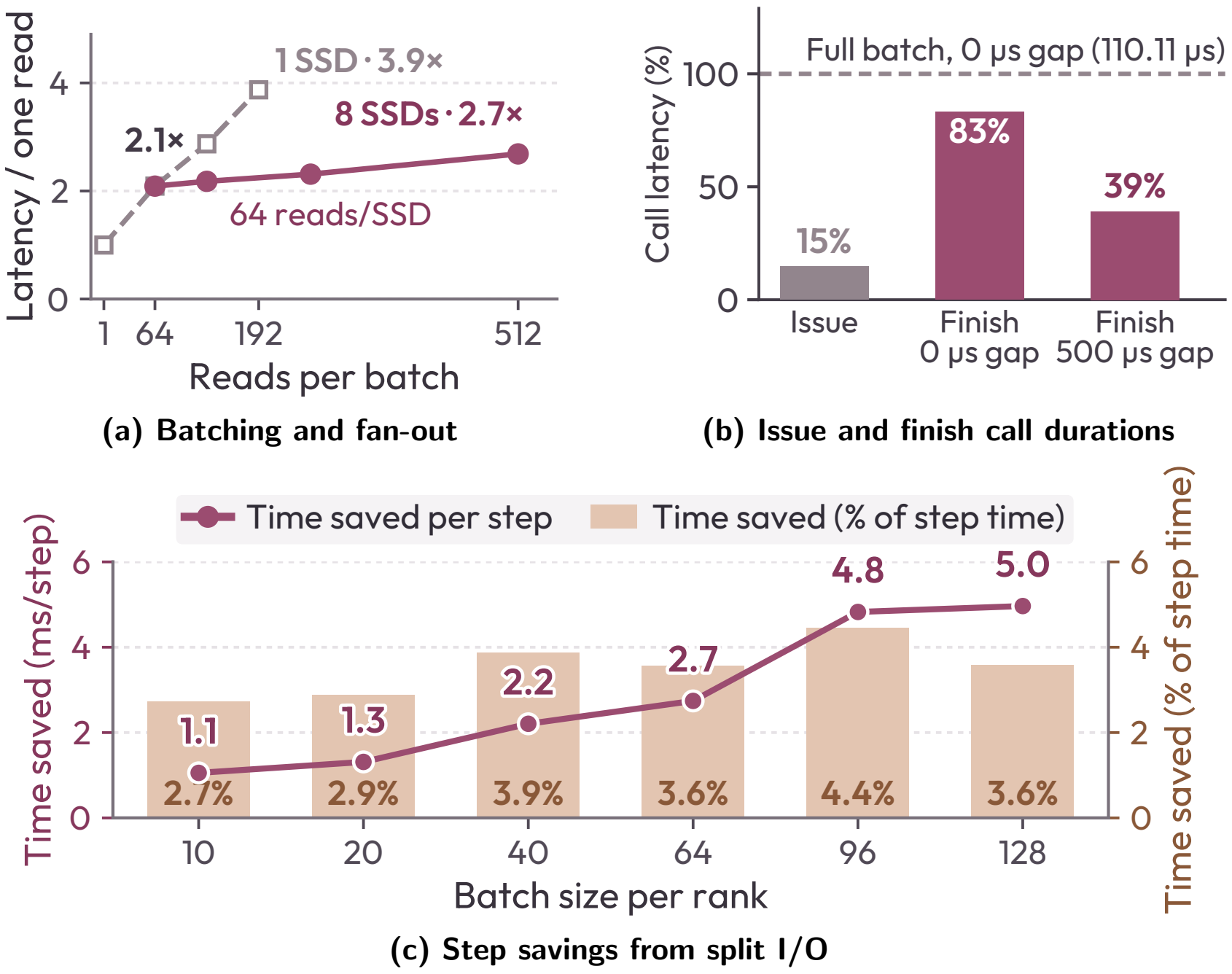}}
\caption{Cross-node transport for KV prefetching.
\textbf{(a)}~Whole-batch latency relative to one 4\,KiB read from a remote SSD. We vary the batch size on one SSD or fix 64 reads per SSD and vary the number of SSDs.
\textbf{(b)}~Median call durations for 150 reads across eight remote SSDs, normalized to the median whole-batch latency with no delay (dashed line, $110.11\,\mu\mathrm{s}$). Submission takes 15\%, and \texttt{finish} takes 83\% when called immediately or 39\% when called $500\,\mu\mathrm{s}$ later.
\textbf{(c)}~The line shows time saved per decode step by deferring completion. The bars express this saving as a percentage of measured decode-step time with SSD-backed KV.}
\label{fig:eval-remote}
\end{figure}

The I/O engine  batches a layer's KV misses to amortize remote coordination
and separates submission from completion so that GPU processors are
available to model kernels while the SSDs service the reads.
Figure~\ref{fig:eval-remote} characterizes these two design choices.
In panels (a) and (b), one GPU reads 4\,KiB blocks from SSDs on a second node.
We use small, pre-read working sets to focus on transport and
queue-control costs. Separate experiments measure aggregate
bandwidth and concurrency.

\noindent\textbf{Batching lowers the amortized cost of remote reads.}
The GPU submits multiple NVMe commands with a single SQ-tail doorbell update per queue batch. On one remote SSD, batches of 64 and 192 reads take only $2.1\times$ and $3.9\times$ as long as a single read, respectively (Figure~\ref{fig:eval-remote}(a)).
For 64 reads, this corresponds to an amortized time of 2.14\,$\mu$s per block, compared with 65.6\,$\mu$s for a single read. Spreading the work across eight SSDs at the same 64 reads per drive increases the batch size eightfold, from 64 to 512 reads, while whole-batch latency rises from 137.02 to 176.13\,$\mu$s.
Across repeated batches, the eight drives deliver $6.1\times$ the single-drive throughput, or 76\% of ideal linear scaling.
For comparison, at 128 requests per decode rank, the serving workload reads 205.9\,MB per rank per step (Figure~\ref{fig:eval-decode-batch}(b)). This averages about 760 blocks per offloaded layer, or 24 reads per SSD per layer across 32 drives.

\noindent\textbf{Time spent in submission and completion.}
Once the GPU submits a batch, the SSDs service the reads independently, allowing the GPU to defer \texttt{finish} until the model needs the KV pages.
Figure~\ref{fig:eval-remote}(b) measures the two calls in a standalone I/O microbenchmark with 150 reads across eight remote SSDs. All three percentages use the same reference: the median elapsed time from the start of submission to the return of
\texttt{finish} when no delay is inserted between the calls ($110.11\,\mu\mathrm{s}$).
Submission takes $16.22\,\mu\mathrm{s}$ (15\% of this reference). The median duration of \texttt{finish} is $91.52\,\mu\mathrm{s}$ (83\%) when invoked immediately after submission and $43.01\,\mu\mathrm{s}$ (39\%) when invoked after a synthetic $500\,\mu\mathrm{s}$ delay. In both cases, timing of \texttt{finish} begins when the call is invoked.

\noindent\textbf{Effect on concurrent model computation.}
We measure layer~31's forward time while prefetching KV for layer~32,
using the same read batch and compute kernels in both schedules.
One schedule launches \texttt{finish} immediately after \texttt{issue}.
The other defers \texttt{finish} to its usual point in the forward
pass, leaving GPU processors available to model kernels during the intervening
SSD service. Across six batch sizes from 10 to 128 requests per rank,
deferring completion reduces median layer-31 forward time by
16.0--75.2\,$\mu$s (2.8--5.6\%). Assuming the same saving at each
of the 66 offloaded layers, we estimate a saving of 1.1--5.0\,ms
per decode step, or 2.7--4.4\% of measured SSD step time
(Figure~\ref{fig:eval-remote}(c)).

\noindent\textbf{Effect of chained submission.}
On the 150-read, eight-SSD workload of Figure~\ref{fig:eval-remote}(b), we compare two
submission protocols. The baseline waits for the submission-queue
(SQ) readback before posting the doorbell write. Chained
submission posts the SQ write, ordering readback, and doorbell
write as one ordered chain. Median submission time falls from
55.26 to 16.22\,$\mu$s, a $3.4\times$ speedup. With
\texttt{issue} and \texttt{finish} called back to back in both
versions, median whole-batch latency falls from 151.39 to
110.11\,$\mu$s, a 27\% reduction.

\begin{figure}[t]
\centering
\subfigbox{0.75}{\input{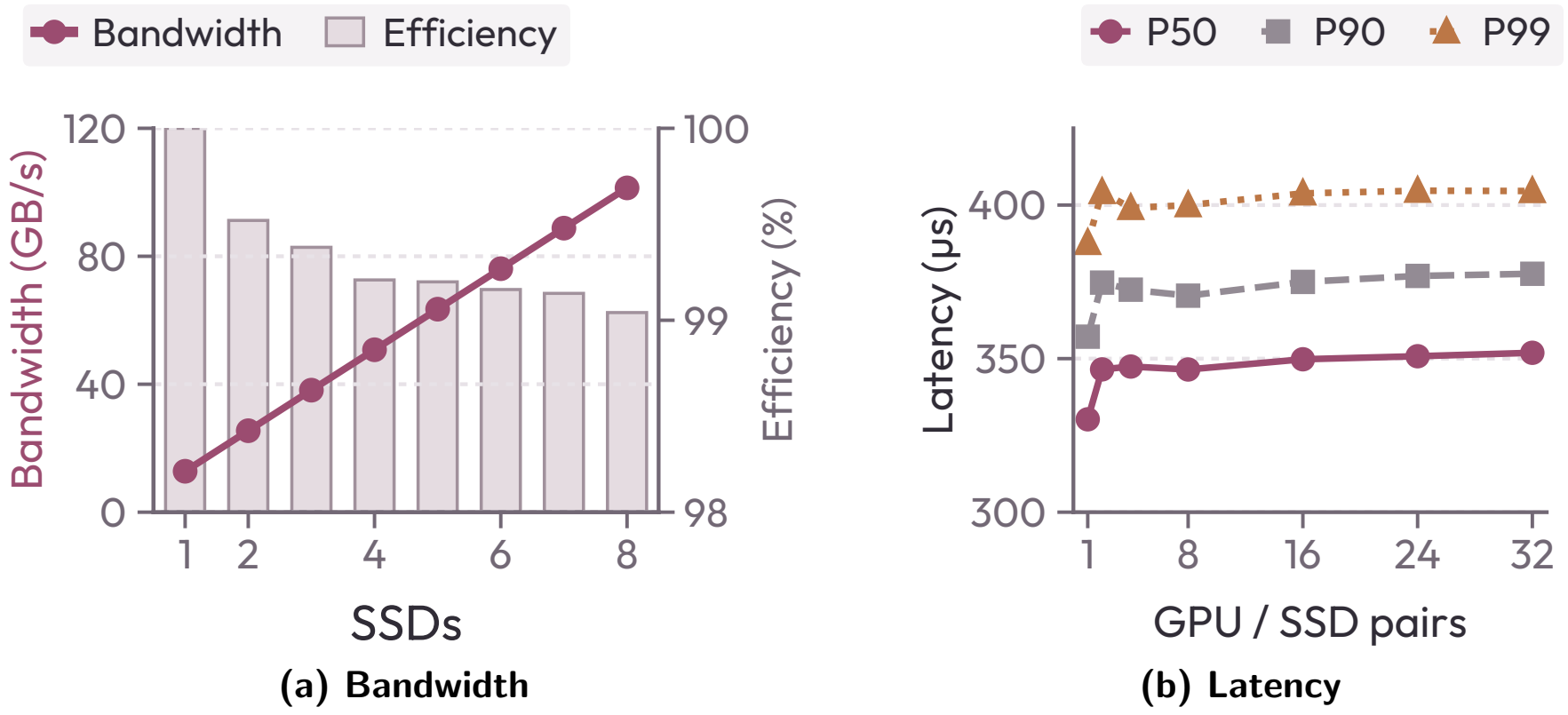}}
\caption{Storage scaling. \textbf{(a)}~Aggregate bandwidth (line, left axis) and linear efficiency (bars, right axis; 98--100\%). \textbf{(b)}~P50/P90/P99 batch service latency as GPU/SSD counts grow together.}
\label{fig:eval-storage-scaling}
\end{figure}

\noindent\textbf{Aggregate bandwidth.} In a separate single-node test, each GPU uses its affinity NIC and each SSD has a dedicated target NIC. Reads cover a 64\,GiB initialized window per SSD. With two in-flight batches of four QPs each per GPU--SSD pair, bandwidth grows $7.92\times$ from one SSD to eight, reaching 99.0\% of linear scaling (Figure~\ref{fig:eval-storage-scaling}(a)).

\noindent\textbf{Cross-node concurrency.} A paced test increases the configuration from 1 to 32 GPUs and SSDs. Up to eight GPUs access local-node SSDs; larger configurations rotate destination nodes under a balanced schedule. Each GPU reads 512 random 4\,KiB blocks (2\,MiB) per batch at a nominal 1\,ms period, using four QPs per pair, queue depth 512, and RR arbitration. Each GPU performs 500 warm-up calls and 20,000 measured calls per round; reported percentiles are medians across three rounds. From 1 to 32 GPUs and SSDs, P50/P99 batch service latency increases by only 6.6\%/4.4\%; from eight local-node GPUs and SSDs to 32 across nodes, the increases are 1.6\%/1.2\%. Across 5.22 million measured calls, there are no I/O or data-validation errors and no service times above 5\,ms.

The paced generator skips missed launch periods, and timing starts after admission. Thus the concurrency results demonstrate stable post-admission service latency, not linear sustained throughput or guaranteed model deadlines.

\section{Discussion}
\label{sec:discussion}

\begin{figure}[!ht]
\centering
\includegraphics[width=\figw{0.75}]{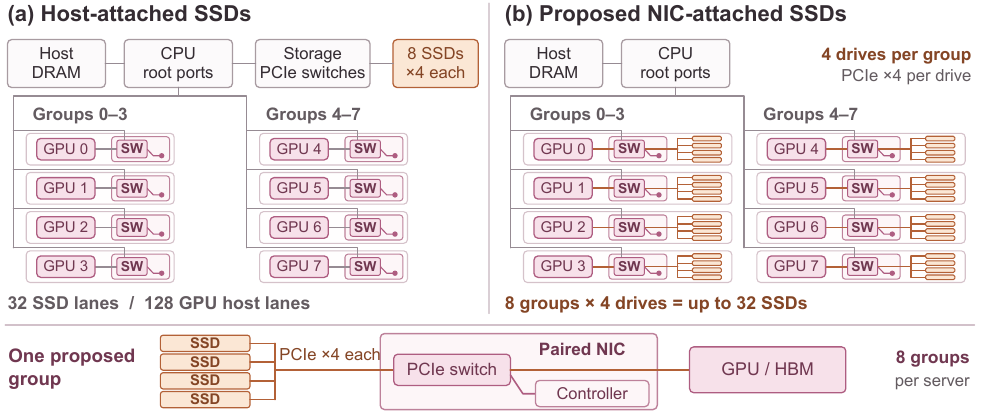}
\caption{SSD attachment in an eight-GPU server. \textbf{(a)}~Host-attached SSDs and GPUs occupy separate PCIe branches. \textbf{(b)}~The proposed layout connects SSDs to the paired NIC's PCIe switch. Orange links trace the peer path to the GPU.}
\label{fig:discussion-pcie}
\end{figure}

\noindent\textbf{Why use an HBM--SSD hierarchy?}
In an HBM--DRAM--SSD hierarchy, a discrete GPU fetches data across PCIe even on a host DRAM cache hit. At a given PCIe generation, the lane count on the narrowest link caps the bandwidth the GPU can obtain from either host DRAM or an SSD array. DRAM serves individual reads faster. With comparable PCIe links, enough drives, and enough independent reads in flight, an SSD array can approach the same bandwidth ceiling. For workloads that can sustain this parallelism and tolerate SSD read latency, we keep the active working set in HBM and the remaining data on SSDs. This two-tier design simplifies the KV storage architecture.

\noindent\textbf{Where host-attached SSDs fall short.}
In the eight-GPU server in Figure~\ref{fig:discussion-pcie}(a), eight $\times 4$ SSDs expose 32 PCIe lanes, while eight $\times 16$ GPU interfaces expose 128. At the same PCIe generation, the SSD interfaces offer one quarter of the aggregate peak bandwidth of the GPU interfaces used to access host DRAM. The placement of the drives also lengthens the path. Traffic from a GPU's paired NIC to a host-attached SSD crosses the CPU root complex to reach the storage branch.

\noindent\textbf{Attaching SSDs to each GPU's paired NIC.}
We propose routing storage lanes from the PCIe switch on each paired NIC to the drive bays (Figure~\ref{fig:discussion-pcie}(b)). With peer routing enabled, an SSD can reach the GPU through the on-card and server PCIe switches, bypassing the CPU root complex. In the proposed layout, each NIC reserves 16 downstream PCIe lanes for four $\times 4$ NVMe SSDs. With a suitable backplane, an eight-GPU server could thus attach up to 32 SSDs and let designers choose the SSD-to-GPU ratio to suit different workloads and offloading strategies.

\section{Related Work}
\label{sec:related}

\noindent\textbf{Sparse attention and early selection.}
Sparse attention ranges from static windows~\cite{Longformer,streamingLLM} and inference-time scoring or eviction~\cite{h2o,snapkv2024,quest,infinigen} to selection learned with the model~\cite{deepseekv3.2,msa2026}. To expose reads before use, prior work reuses selections across steps~\cite{zheng2026solidattention,freekv2026} or layers~\cite{indexcache2026,longcat2026}, speculates from earlier states~\cite{janus2026,dualdecoder2026}, or lags the indexer by one layer~\cite{mli2026}. These either leave corrective reads on the critical path, lose long-range retrieval, or leave too little slack to hide both indexing and remote SSD reads. \sysname instead trains each layer's indexer with 2-layer lookahead, so attention consumes the early selection directly without correction, and compresses the index so that it stays resident in HBM and fits within the MoE interval.

\noindent\textbf{KV offloading for sparse attention.}
HiSparse~\cite{hisparse2026}, ECHO~\cite{echo2026}, ESS~\cite{ess2025}, and retrieval-based decoders~\cite{shadowkv2024,retroinfer2026} keep the full history in host DRAM, whose cost and capacity limit retention (Section~\ref{sec:bg}). SolidAttention~\cite{zheng2026solidattention} and Janus~\cite{janus2026} use local SSDs but keep the model fixed, relying on step reuse or speculation with corrective reads. \sysname instead serves a disaggregated remote SSD pool without a DRAM tier.

\noindent\textbf{KV storage for disaggregated serving.}
Mooncake~\cite{mooncake2025}, LMCache~\cite{liu2025lmcache}, Strata~\cite{strata2026}, FlatCake~\cite{flatcake2026}, and Tutti~\cite{tutti2026} manage dense KV across HBM, DRAM, and SSDs for prefix reuse and prefill--decode disaggregation~\cite{distserve2024,splitwise2024}, where read sets are known before execution. Sparse attention breaks this assumption, since each layer's reads depend on its hidden state.

\noindent\textbf{GPU-initiated storage access.}
BaM~\cite{bam2023}, GoFS~\cite{gofs2025}, AGILE~\cite{agile2025}, and CoPilotIO~\cite{copilotio2026} let GPUs drive local NVMe queues, while remote SSDs are reached through NVMe-oF~\cite{gds} or CPU relays~\cite{tutti2026}. \sysname's GPU-driven I/O engine extends GPU-initiated access across nodes via one-sided RDMA to remote queues and doorbells, with no per-I/O CPU work at either endpoint.

\section{Conclusion}
\label{sec:conclusion}

Serving long-horizon, multi-turn agents at scale demands retaining tens of terabytes of KV histories that outgrow GPU HBM and are prohibitively costly in host DRAM, yet treating the model as a black box leaves disaggregated SSDs too slow for sparse attention. We presented \sysname, a model--storage co-design that turns context-selection timing and granularity into joint design choices across the model and storage stack, serving sparse attention directly from an HBM--SSD hierarchy without a host-DRAM tier. A trained 2-layer lookahead exposes each layer's exact read set early, eliminating re-indexing and corrective reads while opening a 1.5-layer window behind model computation. Within that window, learned Softmax Pool FP4 compression keeps full indices resident in HBM, a 4\,KiB page-aligned shared-KV layout maps each miss to one SSD read, a prefill-warmed global LRU planner bounds miss bursts, and an execution-graph-integrated, GPU-driven RDMA--NVMe engine batches cross-node reads without per-I/O CPU work or resident GPU polling. On the 3T-parameter-class \model{} replaying production agentic sessions, \sysname preserves model accuracy while achieving HBM-level serving performance directly from SSDs: it scales beyond HBM and host-DRAM limits to sustain $1.25$--$1.39\times$ higher throughput under a 25\,ms median-TPOT target than DRAM-backed and HBM-only baselines, and delivers $1.5$--$1.8\times$ the throughput of Janus at 48--52\% lower median TPOT---turning disaggregated SSD pools into a first-class memory tier for agentic LLM serving.

\clearpage
\bibliography{reference}

\end{document}